\documentclass[trackchanges]{aastex701}

\newcommand{\skycoord}{\bm{\hat{n}}}
\newcommand{\sinc}{\operatorname{sinc}}

\usepackage{amsmath, amsthm, amssymb, commath, graphicx, bbold, endnotes, graphicx, subfigure, multirow, comment, mathtools, bm}

\begin{document}

\title{Bandwidth Smearing and Time Decorrelation in Widefield Radio Astronomy}

\author[orcid=0000-0003-4980-2736,sname='Byrne']{Ruby L Byrne}
\affiliation{Department of Astronomy, California Institute of Technology, Pasadena, CA 91125, USA}
\affiliation{Owens Valley Radio Observatory, California Institute of Technology, Big Pine, CA 93513, USA}
\email[show]{rbyrne@caltech.edu}

\begin{abstract}

Radio interferometers generate time- and frequency-dependent visibility data. Averaging these visibilities in time and frequency improves sensitivity and reduces data volume, but excessive averaging decorrelates the signal. Here we present a detailed exploration of these effects. We re-derive and expand upon the common expressions used to quantify bandwidth smearing and time decorrelation, and we explore the mitigating effects of delay tracking and fringe stopping. In the widefield limit, we show that the optimal fringe stopping approach differs from the typically-used approach of phasing to the center of the field of view.

\end{abstract}



\section{Introduction} 

Radio interferometry generates measurements of incident electromagnetic radiation by correlating signals from two antenna elements, producing a visibility. Implicit in this process is signal accumulation over some time and frequency interval. While increasing the accumulation in time and frequency can improve the visibility signal-to-noise while reducing the data volume, large time intervals and coarse frequency channelization pose challenges. They preclude measurements of narrowband or fast astrophysical phenomena, induce decorrelation that limits the measurement's signal-to-noise, distort the instrumental point spread function, limit the instrument's field of view, and complicate data simulation and analysis by introducing baseline- and direction-dependent perturbations to the instrument response.

Decorrelation from bandwidth smearing and time integration has long been recognized in radio astronomy, and foundational texts in the field note their impact on interferometric measurements, cite approximate upper bounds on the acceptable size of time intervals and frequency channels based on instrument parameters, and prescribe mitigation strategies such as delay tracking and fringe stopping (see, for example, \citealt[ch.\ 2]{Taylor1999}, and \citealt[ch.\ 9]{Wilson2014}). However, a more thorough treatment of these effects is now warranted. Next-generation widefield radio interfometers are able to support more antennas than ever before, enabling instruments capable of instantaneously measuring the entire sky horizon-to-horizon with excellent resolution. These instruments are particularly affected by decorrelation in time and frequency, which scales with resolution and field-of-view. Furthermore, precision measurement applications, including 21 cm cosmology \citep{Furlanetto2006, Morales2010, Pritchard2012, liu2020}, require extremely precise instrument simulations for signal modeling and calibration. Current simulations often neglect or approximate decorrelation effects, and better characterization of these effects can improve simulation fidelity.

Here we revisit bandwidth smearing and time decorrelation with precise, analytic calculations. We describe optimal mitigation strategies that build upon the typical delay tracking and fringe stopping approaches used in the field. We show that, for widefield instruments, the optimal phase center is counterintuitively not coincident with the center of the field of view (often called the ``pointing center'' for a steerable instrument), and that different phase centers should be used to correct for each bandwidth smearing and time decorrelation. For the next generation of widefield radio telescopes, these insights and calculations allow for more accurate instrument characterization, more optimal data processing, and more precise signal forecasting.

\begin{table}[h!]
\centering
\begin{tabular}{||c | p{15cm} ||} 
 \hline
 Variable & Definition \\ [0.5ex] 
 \hline\hline
 $f$ &  frequency \\
 \hline
 $t$ & time  \\
 \hline
 $\Delta f$ & frequency channel width \\
 \hline
 $\Delta t$ & integration time \\
 \hline
 $c$ & speed of light  \\
 \hline
 $\hat{\boldsymbol{n}} $ & directional unit vector denoting a position on the sky \\
 \hline
 $\boldsymbol{r}_j$ & position of antenna $j$ \\
  \hline
 $\boldsymbol{d}_{jk}$ & baseline vector corresponding to the distance between antennas $j$ and $k$ in physical distance units \\
 \hline
 $\boldsymbol{u}_{jk}(f)$ & baseline vector corresponding to the distance between antennas $j$ and $k$ in units of wavelengths, with components $(u_{jk}(f), v_{jk}(f), w_{jk}(f))$ \\
 \hline
 $E(\hat{\boldsymbol{n}}, f, t)$ & electric field signal component from direction $\hat{\boldsymbol{n}}$, for a single polarization \\
 \hline
 $A_j(\hat{\boldsymbol{n}}, f)$ & antenna beam for antenna $j$, for a single polarization \\
 \hline
 $V_j(f, t)$ & voltage signal measured by antenna $j$ \\
 \hline
 $d\Omega$ & solid angle differential element \\
 \hline
 $v_{jk}(f, t)$ & visibility formed by correlating voltages from antennas $j$ and $k$ \\

 \hline
 $S(\hat{\boldsymbol{n}},f,t)$ & sky signal (coherency), equal to the squared amplitude of the electric field signal, for a single polarization \\
 \hline
 $B_{jk}(\hat{\boldsymbol{n}},f)$ & baseline beam for pair of antennas $\{j, k\}$ and a single polarization \\
 \hline
 $\theta$ & zenith angle \\
 \hline
 $\phi$ & azimuthal angle \\
 \hline
 $l$ & east-west tangent plane projected sky coordinate \\
 \hline
 $m$ & north-south tangent plane projected sky coordinate \\
 \hline
 $\alpha$ & right ascension (RA) \\
 \hline
 $\delta$ & declination (Dec) \\
  \hline
 $\alpha_\text{zen}(t)$ & right ascension of zenith \\
 \hline
 $\delta_\text{zen}$ & declination of zenith \\
  \hline
 $\omega$ & Earth's angular velocity \\
 \hline
 $S_0$ & point source flux density \\
 \hline
 $\hat{\boldsymbol{n}}_0(t)$ & point source direction, with tangent plane projected coordinates $(l_0(t), m_0(t))$ \\
 \hline
 $\Delta v_{jk}(\skycoord_0(t), f, t)$ & point source contribution to visibility $v_{jk}(f, t)$ \\
 \hline
 $D_\text{freq}$ & bandwidth smearing decorrelation factor \\
 \hline
 $D_\text{time}$ & time decorrelation factor \\
 \hline
 $D$ & decorrelation factor for combined bandwidth smearing and time decorrelation \\
  \hline
 $\phi_{jk}(f, t)$ & phase term that encodes delay tracking and/or fringe stopping \\
 \hline
 $\hat{\boldsymbol{n}}_\text{pc}$ & phase center for delay tracking and/or fringe stopping, with astrophysical coordinates $(\alpha_\text{pc}, \delta_\text{pc})$ and tangent plane projected coordinates $(l_\text{pc}(t), m_\text{pc}(t))$ \\
 [1ex] 
 \hline
\end{tabular}
\caption{Table of variables used throughout this paper. Bold symbols represent vectors. The hat symbol $\hat{}$ denotes a unit vector, and an overdot $\dot{}$ indicates the time derivative. Primed values, such as $f'$ and $t'$, distinguish variables of integration.}
\label{tab:variables}
\end{table}

\S\ref{s:measurement_eq} derives the measurement equation, which defines the radio interferometric response to incident signals. \S\ref{s:freq_decorr} explores the impact of frequency decorrelation, or bandwidth smearing, which produces direction-dependent signal suppression due to the non-zero bandwidth of each measured frequency channel. \S\ref{s:time_decorr} describes time decorrelation, from the apparent motion of sources during a unit of integration time. \S\ref{s:time_and_freq_decorr} discusses the combined impact of bandwidth smearing and time decorrelation. Table \ref{tab:variables} provides a list of variables used throughout the paper.

\section{The Measurement Equation}
\label{s:measurement_eq}

In this section, we re-derive the radio astronomy measurement equation. We include explicit dependence on the visibilities' time and frequency resolution to establish the foundational equations used throughout the paper. Here we present the unpolarized derivation; all expressions correspond to a single signal polarization mode and a single antenna polarization. For a detailed description of polarized interferometry, see \citealt{Hamaker1996a, Hamaker1996b, Smirnov2011, Byrne2022a}.

The basis of radio astronomy is that electromagnetic radiation from astronomical sources induces a voltage in each antenna. For a given antenna $j$, the induced voltage at frequency $f$ and time $t$ is
\begin{equation}
    V_{j}(f, t) = \int A_j(\skycoord, f) E(\skycoord, f, t) e^{2\pi i f \skycoord \cdot \bm{r}_j/c}  \, d\Omega
\end{equation}
\citep[ch.\ 1]{Taylor1999}. Here $E_s(\skycoord, f, t)$ is the contribution to the electric field signal from a given point on the sky $\skycoord$.\footnote{Here the $t$-dependence of the electric field signal encodes intrinsic time variation of the source as well as its rotation overhead over the course of a sidereal day. We use the traditional radio astronomy convention of a fixed array and time-variant sky signal that rotates overhead. Other approaches, such as m-mode analysis \citep{Shaw2014, Eastwood2018}, use the opposite convention, in which the sky is taken to be fixed and the array varies with the Earth's rotation.} The exponential term captures the electromagnetic wave's propagator, where $c$ is the speed of light and $c/f$ is the wavelength. $\bm{r}_j$ is the vector location of antenna $j$, defined with respect to an arbitrary location. $A_j(\skycoord, f)$ is the antenna beam, a constant of proportionality that encodes the electromagnetic response of antenna $j$ to each direction on the sky. The beam is complex-valued; its amplitude encodes the direction-dependent antenna sensitivity. The integral $\int d\Omega$ denotes integrating over all solid angles of the visible sky.\footnote{A fully polarized treatment would take $E_s(\skycoord, f)$ to be a 2-element vector, corresponding to two independent polarization modes, and $A_j(\skycoord, f)$ would be a $2 \times 2$ Jones matrix mapping the relationship between the instrumental and sky polarizations. Here we present an upolarized treatment corresponding to a single signal polarization mode and single antenna polarization.}

In the simplest case, visibilities are generated by multiplying voltage signals from two antennas and averaged in time and frequency. We get that the visibility from a pair of antennas $\{ j, k\}$ is
\begin{equation}
    v_{jk}(f, t) = \frac{1}{\Delta f \Delta t} \int_{f-\Delta f/2}^{f+\Delta f/2} df' \int_{t-\Delta t/2}^{t+\Delta t/2} dt' \, V_{j}(f', t') V^*_{k}(f', t').
\end{equation}
Here $\Delta f$ represents the frequency channel width and $\Delta t$ represents the integration time. $f$ denotes the frequency at the center of the channel, and $t$ denotes the time at the center of the integration; we use primed variables $f'$ and $t'$ to differentiate these from the variables of integration. The asterisk $*$ denotes the complex conjugate.

Expanding this expression gives
\begin{equation}
\begin{split}
    v_{jk}(f, t) =& \frac{1}{\Delta f \Delta t} \int_{f-\Delta f/2}^{f+\Delta f/2} df' \int_{t-\Delta t/2}^{t+\Delta t/2} dt' \\
    & \left[ \int d\Omega \, A_j(\skycoord, f') e^{2\pi i f' \skycoord \cdot \bm{r}_j/c} E(\skycoord, f', t') \right] \left[ \int d\Omega' \, A_k(\skycoord', f') e^{2\pi i f' \skycoord' \cdot \bm{r}_k/c} E(\skycoord', f', t') \right]^*.
\end{split}
\end{equation}
The electric field at different locations on the sky is uncorrelated, so we can make the approximation
\begin{equation}
    \langle E(\skycoord, f, t) E^*(\skycoord', f, t) \rangle \approx \langle |E(\skycoord, f, t)|^2 \rangle \delta^3(\skycoord-\skycoord'),
\end{equation}
where $\delta^3$ is the 3-D Dirac delta function and the angled brackets $\langle \rangle$ denote the time average \citep[ch.\ 1]{Taylor1999}. We then get that
\begin{equation}
    v_{jk}(f, t) = \frac{1}{\Delta f \Delta t} \int d\Omega \int_{f-\Delta f/2}^{f+\Delta f/2} df'  \, A_j(\skycoord, f') A_k^*(\skycoord, f') e^{2\pi i f' \skycoord \cdot (\bm{r}_j-\bm{r}_k)/c}  \int_{t-\Delta t/2}^{t+\Delta t/2} dt' \, \langle |E(\skycoord, f', t')| ^2 \rangle.
\end{equation}

We can now combine terms: 
\begin{equation}
    \bm{d}_{jk} = \bm{r}_j-\bm{r}_k
\end{equation}
is the baseline vector in physical distance units, such as meters, and
\begin{equation}
\bm{u}_{jk}(f) = 
\frac{f}{c} \bm{d}_{jk}
\label{eq:baseline_def}
\end{equation}
is the baseline vector in units of wavelengths. For a coplanar array, the set of baseline vectors $\bm{u}_{jk}(f)$ spans the so-called $\textit{uv}$ plane.
\begin{equation}
    S(\skycoord, f, t) = \langle |E(\skycoord, f, t)|^2 \rangle
\end{equation}
is the sky signal, or coherency, and
\begin{equation}
    B_{jk}(\skycoord, f) = A_j(\skycoord, f) A_k^*(\skycoord, f)
\end{equation}
is the baseline beam. The simplified expression then becomes
\begin{equation}
    v_{jk}(f, t) = \frac{1}{\Delta f \Delta t} \int d\Omega \int_{f-\Delta f/2}^{f+\Delta f/2} df'  \, B_{jk}(\skycoord, f') e^{2\pi i \skycoord \cdot \bm{u}_{jk}(f')}  \int_{t-\Delta t/2}^{t+\Delta t/2} dt' \, S(\skycoord, f', t').
\label{eq:meas_eq_integrated}
\end{equation}

Next we can expand the dot product $\skycoord \cdot \bm{u}_{jk}(f)$. We define the components of the baseline vector as $\bm{u}_{jk}(f) = (u_{jk}(f), v_{jk}(f), w_{jk}(f))$. The standard convention is that $u_{jk}(f)$ and $v_{jk}(f)$ are perpendicular to zenith and chosen to be aligned with the cardinal directions. For a near-coplanar array, the ``\textit{w}-terms'' $w_{jk}(f)$ encode deviations from coplanarity. We can decompose the unit vector $\skycoord$ in the same directions: $\skycoord = (\sin \theta \cos \phi, \sin \theta \sin \phi, \cos \theta)$, where $\theta$ and $\phi$ are the zenith angle and azimuthal angle, respectively. If we assume a ground-based instrument and a hemisphere visible sky bounded by a horizon, we can further define new variables 
\begin{equation}
l=\sin \theta \cos \phi
\label{eq:l_def}
\end{equation}
and 
\begin{equation}
m=\sin \theta \sin \phi,
\label{eq:m_def}
\end{equation}
each ranging from -1 to 1. We then get that $\skycoord = (l, m, \sqrt{1-l^2-m^2})$, and the dot product becomes
\begin{equation}
    \skycoord \cdot \bm{u}_{jk}(f) = lu_{jk}(f)+mv_{jk}(f)+\sqrt{1-l^2-m^2} w_{jk}(f).
\label{eq:dot_prod_expanded}
\end{equation}
The differential element $d\Omega = \sin \theta \, d\theta \, d\phi = \frac{dl \, dm}{\sqrt{1-l^2-m^2}}$ (\citealt[ch.\ 2]{Taylor1999}; \citealt[ch.\ 3]{Thompson2001}; \citealt[ch.\ 9]{Wilson2014})\footnote{
We can explicitly derive the differential element from the determinant of the Jacobian: $dl \, dm = \left(\frac{dl}{d\theta} \frac{dm}{d\phi} - \frac{dl}{d\phi} \frac{dm}{d\theta} \right) d\theta \, d\phi$. From Equations \ref{eq:l_def} and \ref{eq:m_def}, this evaluates to $dl \, dm = \cos \theta \sin \theta \, d\theta \, d\phi$, and $\cos \theta = \sqrt{1-l^2-m^2}$. It follows that $d\Omega = \sin \theta \, d\theta \, d\phi = \frac{dl \, dm}{\sqrt{1-l^2-m^2}}$.
}. The expression for the visibility becomes
\begin{equation}
\begin{split}
    v_{jk}(f, t) = \frac{1}{\Delta f \Delta t} \int_{-1}^1 dl \int_{-1}^1 dm \, \frac{1}{\sqrt{1-l^2-m^2}} \int_{f-\Delta f/2}^{f+\Delta f/2} df'  \, & B_{jk}(l, m, f') e^{2 \pi i \left[ lu_{jk}(f')+mv_{jk}(f')+\sqrt{1-l^2-m^2} w_{jk}(f')\right]} \\
    & \times \int_{t-\Delta t/2}^{t+\Delta t/2} dt' \, S(l, m, f', t').
\end{split}
\label{eq:meas_eq_full}
\end{equation}

If we assume a coplanar array, such that $w_{jk}(f)=0$, and in the limit that $\Delta f$ and $\Delta t$ are infinitesimal, the measurement equation takes on the simple form
\begin{equation}
    v_{jk}(f, t) = \int_{-1}^1 dl \int_{-1}^1 dm \, \frac{B_{jk}(l, m, f)}{\sqrt{1-l^2-m^2}} e^{2 \pi i \left[ lu_{jk}(f)+mv_{jk}(f)\right]} S(l, m, f, t)
\label{eq:meas_eq_noint}
\end{equation}
\cite[ch.\ 1]{Taylor1999}.
This is equivalent to a 2-D Fourier transform of the apparent sky sampled by the baseline vector, where the apparent sky $S_\text{app}$ is defined as
\begin{equation}
    S_\text{app}(l, m, f, t) = \frac{B_{jk}(l, m, f)}{\sqrt{1-l^2-m^2}} S(l, m, f, t).
\end{equation}

Many instruments and analyses apply an additional complex phase term to the visibilities before accumulating in time and frequency. That term can, in principle, be baseline-, time-, and frequency-dependent. The measurement equation from Equation \ref{eq:meas_eq_full} then becomes
\begin{equation}
\begin{split}
    v_{jk}(f, t) = \frac{1}{\Delta f \Delta t} \int_{-1}^1 dl \int_{-1}^1 dm \, \frac{1}{\sqrt{1-l^2-m^2}} \int_{f-\Delta f/2}^{f+\Delta f/2} df'  \, & B_{jk}(l, m, f') e^{2 \pi i \left[ lu_{jk}(f')+mv_{jk}(f')+\sqrt{1-l^2-m^2} w_{jk}(f')\right]} \\
    & \times \int_{t-\Delta t/2}^{t+\Delta t/2} dt' \, S(l, m, f', t') e^{2\pi i \phi_{jk}(f',t')},
\end{split}
\label{eq:phasing}
\end{equation}
where $\phi_{jk}(f',t')$ denotes the phase term. This term can be tuned to mitigate the effects of time and frequency decorrelation through delay tracking and fringe stopping, as we will show in subsequent sections.

In the literature, it is common to set $\phi_{jk}(f,t)=-w_{jk}(f)$ to enforce that the visibilities produced by a point source at $l=m=0$ are real-valued. In the limit that $\Delta f$ and $\Delta t$ are infinitesimal, the measurement equation then becomes
\begin{equation}
\begin{split}
    v_{jk}(f, t) = \int_{-1}^1 dl \int_{-1}^1 dm \, & \frac{B_{jk}(l, m, f)}{\sqrt{1-l^2-m^2}} e^{2 \pi i \left[ lu_{jk}(f)+mv_{jk}(f)+\left( \sqrt{1-l^2-m^2} - 1 \right) w_{jk}(f)\right]} S(l, m, f, t),
\end{split}
\label{eq:meas_eq_with_zenith_tracking}
\end{equation}
with an additional factor in the exponent. This is the measurement equation presented in, for example, Equation 2.21 in \citealt{Taylor1999}, Equation 3.7 in \citealt{Thompson2001}, and in \citealt{Cornwell2008}, among other sources. Constructing visibilities in this way allows for image reconstruction by gridding visibilities to a 2D \textit{uv} plane, even in the presence of non-zero \textit{w}-terms, although such a reconstruction may be non-optimal because it does not account for Fresnel diffraction from non-coplanar baselines or off-axis observations. More optimal imaging algorithms account for non-zero \textit{w}-terms through faceting, \textit{w}-stacking, \textit{w}-snapshots, or \textit{w}-projection \citep{Cornwell1992, Cornwell2008, Cornwell2012, Offringa2014, pratley2019}.

The remainder of this paper explores in detail how time and frequency integration perturb visibilities, and the direction- and baseline-dependent impacts of those perturbations.

\section{Bandwidth Smearing}
\label{s:freq_decorr}

\begin{figure}
    \centering
    \includegraphics[width=\linewidth]{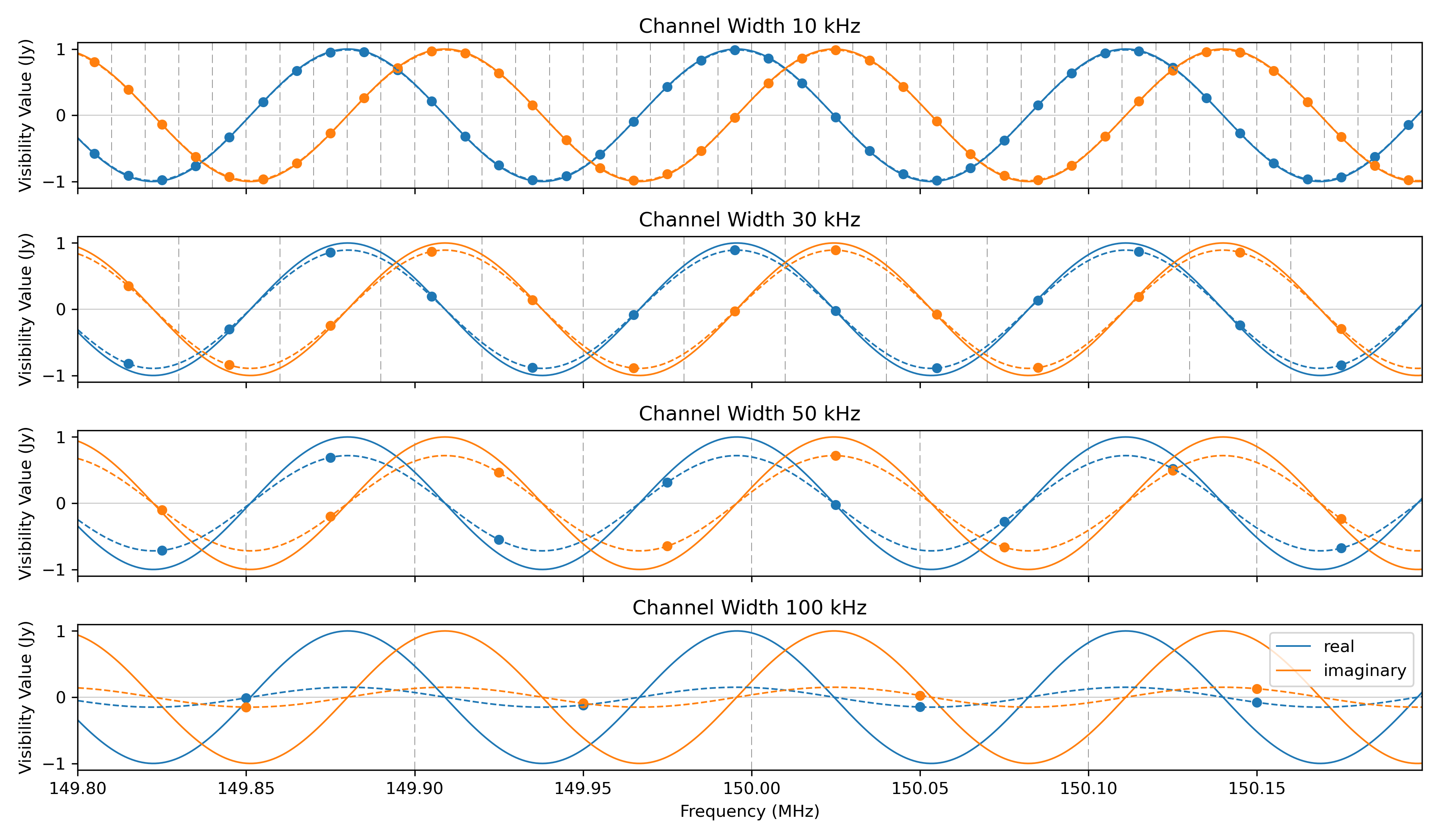}
    \caption{Simulation of the visibility induced by a single point source as a function of frequency. The simulation corresponds to a 3 km baseline and a point source with an apparent intensity of 1 Jy located at a zenith angle of $30^\circ$, in the azimuth direction parallel to the baseline orientation. The solid curves indicate the true underlying signal, the points represent the channel-averaged measured signal, and the dashed curves show the sinusoidal fit to the measurements. For large channel widths, the amplitude of the dashed curves becomes small, indicating decorrelation and signal loss.}
\label{fig:freq_sim}
\end{figure}

Frequency decorrelation---or bandwidth smearing---emerges because the baseline length, in units of wavelengths, varies as a function of frequency. This frequency dependence induces a phase offset in the resulting visibility. At different frequencies, the visibility induced by a single off-axis source will rotate through the complex plane (see Figure \ref{fig:freq_sim}). The rate at which the phase varies depends on the baseline length, with longer baselines varying more rapidly, and on the zenith angle of the source, with sources near the horizon inducing more rapid variation.\footnote{This effect produces the much-studied ``foreground wedge'' effect in 21 cm cosmology analyses \citep{Datta2010, Morales2012, Vedantham2012, Parsons2012, Trott2012, Hazelton2013, Thyagarajan2013, Dillon2013, Thyagarajan2015}.} From the perspective of decorrelation, it means that accumulation over large frequency intervals reduces the visibility amplitude; in extreme cases, it completely obfuscates the signal. For a synthesized array PSF, the impact of frequency decorrelation is to smear the PSF in the radial direction. This leads to direction-dependent degradation of the image resolution and source distortion.

\subsection{Decorrelation from Bandwidth Smearing}

In this section, we derive the impact of frequency decorrelation on visibilities while neglecting the effect of time decorrelation. To this end, we take the limit that the time interval $\Delta t$ is infinitesimal (in subsequent sections we relax this assumption). At an instantaneous time, the measurement equation from Equation \ref{eq:meas_eq_integrated} becomes
\begin{equation}
    v_{jk}(f) = \frac{1}{\Delta f} \int d\Omega \int_{f-\Delta f/2}^{f+\Delta f/2} df'  \, B_{jk}(\skycoord, f') e^{2 \pi i \skycoord \cdot \bm{u}_{jk}(f')} S(\skycoord, f').
\end{equation}
If we assume that the beam and sky vary negligibly over the frequency interval $\Delta f$, the frequency dependence comes only from the baseline vector components. From Equation \ref{eq:baseline_def}, this dependence is simply
\begin{equation}
    \bm{u}_{jk}(f') = \frac{f'}{f} \bm{u}_{jk}(f).
\label{eq:bl_freq_dependence}
\end{equation}
Plugging this into the measurement equation, we get
\begin{equation}
    v_{jk}(f) = \frac{1}{\Delta f} \int d\Omega \, B_{jk}(\skycoord, f) S(\skycoord, f) \int_{f-\Delta f/2}^{f+\Delta f/2} df'  \, e^{2 \pi i \frac{f'}{f} \skycoord \cdot \bm{u}_{jk}(f)}.
\end{equation}
Evaluating the integral returns a sinc function with argument proportional to the frequency interval $\Delta f$:
\begin{equation}
    v_{jk}(f) = \int d\Omega \, B_{jk}(\skycoord, f) S(\skycoord, f) e^{2\pi i \skycoord \cdot \bm{u}_{jk}(f)} \sinc \left( \pi \frac{\Delta f}{f} \skycoord \cdot \bm{u}_{jk}(f) \right).
\end{equation}
Here we have re-derived an expression consistent with Equation 6.69 of \citealt{Thompson2001} and Equation 2.13 of \citealt{Taylor1999}.

We can define a baseline-, position-, and frequency-dependent ``decorrelation factor'' that encodes the impact of frequency decorrelation as
\begin{equation}
    D_\text{freq}(\Delta f, f, \skycoord, \bm{u}_{jk}(f)) = 1- \frac{\left| \Delta v_{jk}(\skycoord, f) \right|}{ \left| \lim_{\Delta f \rightarrow 0} \Delta v_{jk}(\skycoord, f)\right|} ,
\label{eq:freq_decorr_def}
\end{equation}
where $\Delta v_{jk}(\skycoord, f)$ is the component of the visibility from emission in a given direction $\skycoord$, such that 
\begin{equation}
    v_{jk}(f) = \int d\Omega \, \Delta v_{jk}(\skycoord, f).
\end{equation}
We then get that
\begin{equation}
    D_\text{freq}(\Delta f, f, \skycoord, \bm{u}_{jk}(f)) = 1 - \left| \sinc \left( \pi \frac{\Delta f}{f} \skycoord \cdot \bm{u}_{jk}(f) \right) \right|.
\end{equation}
Values of 1 mean that a given source completely decorrelates and cannot be measured by the baseline in question, while 0 is the ideal case of no decorrelation.

If we recast this expression in terms of the physical baseline vector $\bm{d}_{jk}$, in units of meters (see Equation \ref{eq:baseline_def}), we find that the frequency decorrelation does not depend on frequency $f$. It depends only on the frequency resolution $\Delta f$:
\begin{equation}
    D_\text{freq}(\Delta f, \skycoord, \bm{d}_{jk}) = 1 - \left| \sinc \left( \pi \frac{\Delta f}{c} \skycoord \cdot \bm{d}_{jk} \right) \right|.
\end{equation}
In terms of the coordinates $(l,m)$ (see Equation \ref{eq:dot_prod_expanded}), this becomes
\begin{equation}
    D_\text{freq}(\Delta f, l, m, \bm{d}_{jk}) = 1 - \left| \sinc \left( \pi \frac{\Delta f}{c} \left[ ld_{jk\,u}+md_{jk\,v}+\sqrt{1-l^2-m^2} d_{jk\,w} \right] \right) \right|,
\end{equation}
where $(d_{jk\,u}, d_{jk\,v}, d_{jk\,w})$ are the components of $\bm{d}_{jk}$.

\begin{figure}
    \centering
    \includegraphics[width=\linewidth]{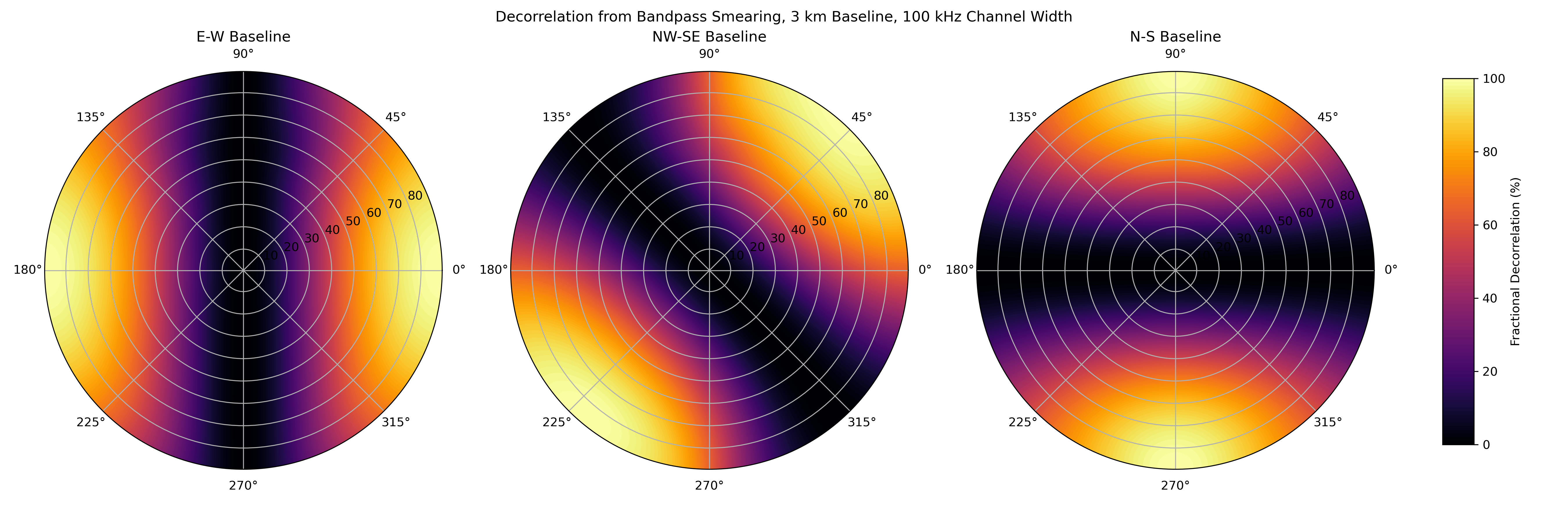}
    \caption{Plots of decorrelation from bandpass smearing as a function of direction on the sky. Here we plot the decorrelation for 3 km baselines with a 100 kHz channel width. Each plot depicts the entire hemisphere horizon-to-horizon, with zenith at the center, east to the left, and west to the right. The baselines are oriented east-west (left), $45^\circ$ west of north (center), and north-south (right). We see that the decorrelation is maximized in the directions parallel to the baseline. A widefield instrument with sensitivity at the horizon will experience significant decorrelation of signals from a 3 km baseline if channels are averaged to 100 kHz.}
\label{fig:freq_decorr}
\end{figure}

\begin{figure}
    \centering
    \includegraphics[width=\linewidth]{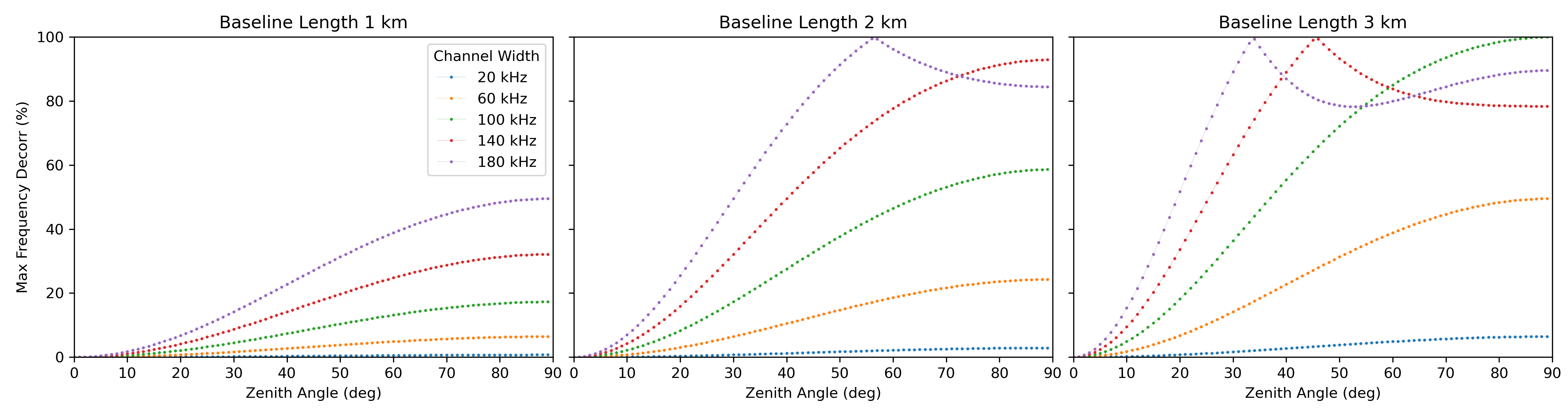}
    \caption{Plots of the maximum decorrelation from bandpass smearing for various channel widths. Each baseline experiences maximum decorrelation in directions parallel to the baseline orientation (see Figure \ref{fig:freq_decorr}). Decorrelation is more severe for long baselines, large channel widths, and far off-axis sources. The left panel corresponds to 1 km baselines, the center corresponds to 2 km baselines, and the right corresponds to 3 km baselines.}
\label{fig:freq_decorr_max}
\end{figure}

Figure \ref{fig:freq_decorr} plots the decorrelation across the sky for 3 km baselines with a 100 kHz channel width. Figure \ref{fig:freq_decorr_max} plots the maximum decorrelation as a function of zenith angle for three different baseline lengths and five channel widths. Note that the maximum decorrelation occurs in the direction parallel to the baseline orientation.

These expressions give the fractional decorrelation of sources at each position on the sky, which does not depend on the beam model or source locations. The total decorrelation fraction of a given visibility could be estimated by multiplying a beam-attenuated sky model by the decorrelation fraction and averaging.

\subsection{Delay Tracking}

Delay tracking eliminates bandwidth smearing in a preferred direction, called the phase center, which we will denote $\skycoord_\text{pc}$. It requires updating the phase term $\phi_{jk}(f')$ from Equation \ref{eq:phasing} at some fine frequency resolution before averaging to the final channelization $\Delta f$.

To minimize decorrelation in direction $\skycoord_\text{pc}$, the phase term becomes
\begin{equation}
    \phi_{jk}(f') = -\frac{f'}{f} \skycoord_\text{pc} \cdot \bm{u}_{jk}(f),
\label{eq:freq_phase_term}
\end{equation}
such that
\begin{equation}
    v_{jk}(f) = \frac{1}{\Delta f} \int d\Omega \, B_{jk}(\skycoord, f) S(\skycoord, f) \int_{f-\Delta f/2}^{f+\Delta f/2} df'  \, e^{2 \pi i \frac{f'}{f} \left( \skycoord - \skycoord_\text{pc} \right) \cdot \bm{u}_{jk}(f)}
\end{equation}
and
\begin{equation}
    D_\text{freq}(\Delta f, \skycoord, \bm{d}_{jk}) = 1 - \left| \sinc \left( \pi \frac{\Delta f}{c} \left( \skycoord - \skycoord_\text{pc} \right) \cdot \bm{d}_{jk} \right) \right|.
\label{eq:freq_decorr}
\end{equation}

If the phase center $\skycoord_\text{pc}$ is equal to zenith, $\phi_{jk}(f,t)=-w_{jk}(f)$. The measurement equation then takes the form of Equation \ref{eq:meas_eq_with_zenith_tracking}. However, the phase center can be set arbitrarily to enhance observations in a preferred direction. This is particularly advantageous for steerable antennas, for which it is typical to set the phase center equal to the pointing center.

Here we have assumed that the delay tracking can be applied to arbitrarily fine frequency channels; in practice, this phase term would be successively applied to discrete frequency channels of some finite width less than $\Delta f$. Equation \ref{eq:freq_decorr} corresponds to what is found in the literature and is a good approximation of the decorrelation when the delay tracking is applied to very fine channel widths, but a more exact expression may be necessary when the delay tracking channel width is coarse. Here we expand upon the current literature and present an expression for decorrelation with delay tracking at finite channel width. For a delay tracking channel width of $\Delta f/N$, such that $N$ discrete phases are applied to each visibility within a total channel width $\Delta f$, we get that
\begin{equation}
    v_{jk}(f) = \frac{1}{\Delta f} \sum_{n=-(N-1)/2}^{(N-1)/2} e^{2 \pi i \phi_{jk}(n)} \int d\Omega \, B_{jk}(\skycoord, f) S(\skycoord, f) \int_{f + \frac{n \Delta f}{N}- \frac{\Delta f}{2N}}^{f + \frac{n \Delta f}{N}+ \frac{\Delta f}{2N}} df'  \, e^{2 \pi i \frac{f'}{f} \skycoord \cdot \bm{u}_{jk}(f)},
\end{equation}
where
\begin{equation}
    \phi_{jk}(n) = -\left( 1 + \frac{n}{N}\frac{\Delta f}{f}\right) \skycoord_\text{pc} \cdot \bm{u}_{jk}(f).
\end{equation}
The decorrelation factor then becomes
\begin{equation}
    D_\text{freq}(\Delta f, \skycoord, \bm{d}_{jk}) = 1 - \frac{1}{N} \left| \sum_{n=-(N-1)/2}^{(N-1)/2} e^{2 \pi i \frac{n}{N}\frac{\Delta f}{c} \left( \skycoord - \skycoord_\text{pc}\right) \cdot \bm{d}_{jk}} \right| \left| \sinc \left(\frac{\pi \Delta f}{cN} \skycoord \cdot \bm{d}_{jk} \right) \right|,
\label{eq:freq_decorr_finite}
\end{equation}
which is equivalent to Equation \ref{eq:freq_decorr} as $N\rightarrow \infty$.

\section{Time Decorrelation}
\label{s:time_decorr}

\begin{figure}
    \centering
    \includegraphics[width=\linewidth]{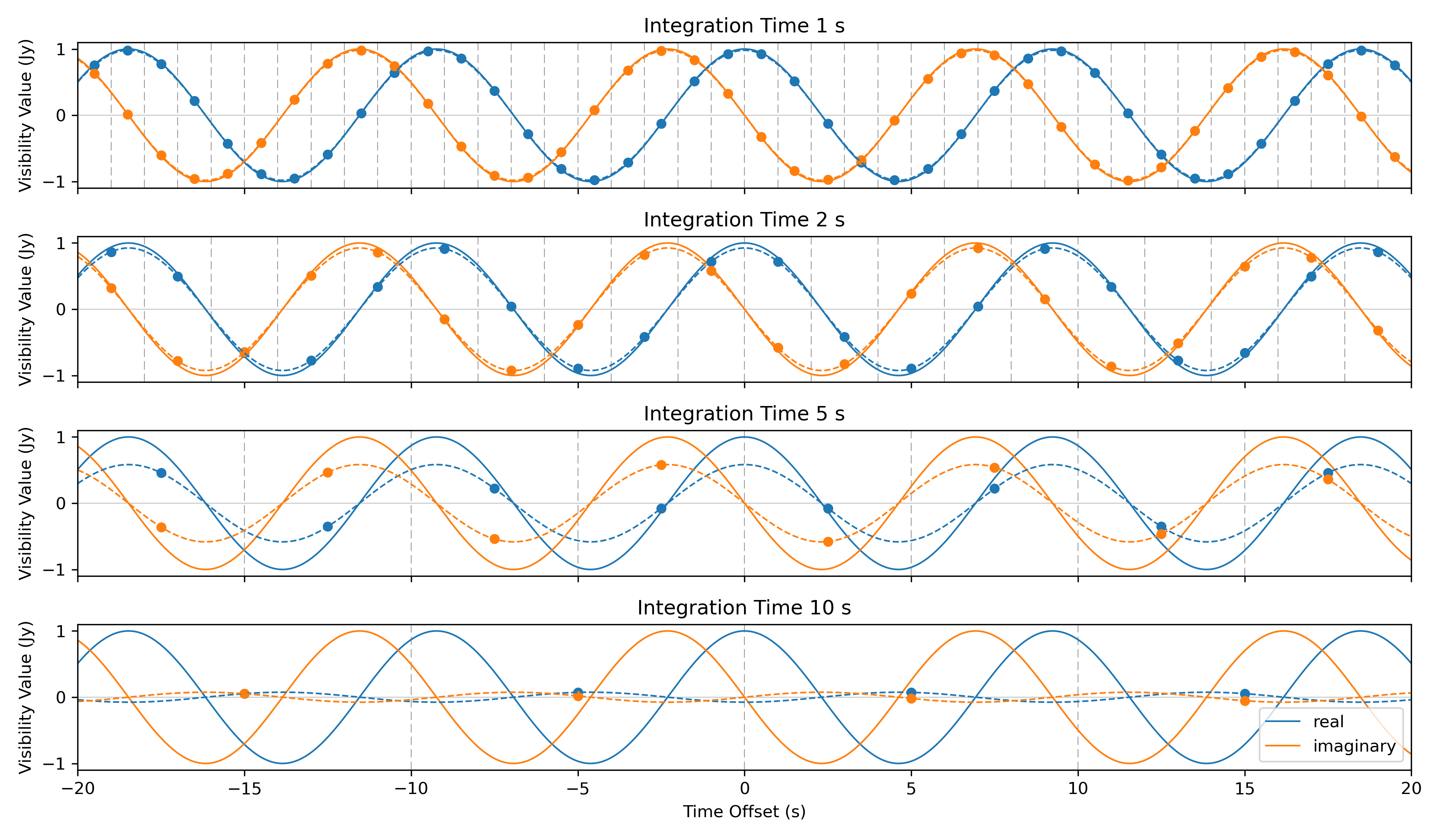}
    \caption{Simulation of the visibility induced by a single point source as a function of time. The simulation corresponds to a 3 km east-west baseline at a latitude of $37^\circ$ and a point source with an apparent intensity of 1 Jy, located $30^\circ$ due south of zenith at time offset 0. The solid curves indicate the true underlying signal, the points represent the time-averaged measured signal, and the dashed curves show the sinusoidal fit to the measurements. For long integration times, the amplitude of the dashed curves becomes small, indicating decorrelation and signal loss.}
\label{fig:time_sim}
\end{figure}

Time decorrelation, like bandwidth smearing, emerges because visibilities are accumulated across phase-dependent variations. For time decorrelation, this phase dependence emerges because of shifting source positions as a function of time (see Figure \ref{fig:time_sim}). Of course, intrinsic source variation, such as from astrophysical transients, and ionospheric scintillation can also induce time-dependent signal variations. In this treatment, we ignore those effects and consider only time decorrelation emerging from the Earth's rotation. Because sources' motions relative to the instrument depend on the instrument latitude, the direction-dependent time decorrelation differs for instruments at different latitudes.

Time decorrelation becomes an appreciable affect when the change in a source's position across the visibilities' accumulation time is comparable to the instrument's spatial resolution. This reduces long baselines' visibility amplitudes and smears imaged sources, leading to reduced sensitivity, resolution degradation, and distortion of the reconstructed image.

The simplest way to mitigate time decorrelation horizon-to-horizon is to reduce the visibility integration time. Noting that time decorrelation predominantly affects long baselines, some instruments adopt baseline-dependent averaging, in which visibilities from short baselines have longer accumulation times than those from longer baselines. This reduces time decorrelation on the longest baselines while preserving reasonable data volumes \citep{Wijnholds2018}.

\subsection{Quantifying Time Decorrelation}
\label{s:time_decorr_derivation}

As in \S\ref{s:freq_decorr}, we can calculate the impact of time decorrelation by beginning with Equation \ref{eq:meas_eq_integrated}, but now we neglect frequency decorrelation and take the limit that $\Delta f \rightarrow 0$. We then get that
\begin{equation}
    v_{jk}(t) = \frac{1}{\Delta t} \int d\Omega \, B_{jk}(\skycoord) e^{2\pi i \skycoord \cdot \bm{u}_{jk}}  \int_{t-\Delta t/2}^{t+\Delta t/2} dt' \, S(\skycoord, t').
\label{eq:time_decorr_meas_eq}
\end{equation}
We now consider the component of the visibility from a single point source on the sky, with emission given by
\begin{equation}
    S(\skycoord, t) = S_0 \, \delta^3\left(\skycoord-\skycoord_0(t)\right),
\end{equation}
where $S_0$ is the source flux density and $\skycoord_0(t)$ is the source direction at time $t$, with time variability owing to the Earth's rotation. Plugging these into the measurement equation, we get that the contribution to the visibility from that source is
\begin{equation}
    \Delta v_{jk}(\skycoord_0(t), t) = \frac{S_0}{\Delta t} \int_{t-\Delta t/2}^{t+\Delta t/2} dt' \, B_{jk}(\skycoord_0(t')) e^{2\pi i \skycoord_0(t') \cdot \bm{u}_{jk}}.
\end{equation}
If we assume that the beam varies negligibly on the spatial scales traced by a source in time interval $\Delta t$, this becomes
\begin{equation}
    \Delta v_{jk}(\skycoord_0(t), t) = \frac{S_0}{\Delta t} B_{jk}(\skycoord_0(t))\int_{t-\Delta t/2}^{t+\Delta t/2} dt' \, e^{2\pi i \skycoord_0(t') \cdot \bm{u}_{jk}}.
\end{equation}

We can simplify the integrand by Taylor expanding the source direction in time:
\begin{equation}
    {\skycoord}_{0}(t') = {\skycoord}_{0}(t)
  + (t' - t)\,{\dot{\skycoord}}_{0}(t) + \mathcal{O}[(t'-t)^2],
\label{eq:taylor_exp}
\end{equation}
where the time derivative is
\begin{equation}
    \dot{\skycoord}_{0}(t) = \left. \frac{d}{dt'} \skycoord_0(t') \right|_{t'=t}.
\end{equation}
This first-order Taylor expansion approximation is valid when the time interval is sufficiently short such that source motion can be considered a straight line (Appendix \ref{app:time_approx} explores the validity of this approximation). Plugging this in gives
\begin{equation}
    \Delta v_{jk}(\skycoord_0(t), t) = \frac{S_0}{\Delta t} B_{jk}(\skycoord_0(t)) e^{2\pi i \skycoord_0(t) \cdot \bm{u}_{jk}} \int_{t-\Delta t/2}^{t+\Delta t/2} dt' \, e^{2\pi i (t'-t)\dot{\skycoord}_0(t) \cdot \bm{u}_{jk}}.
\label{eq:time_decorr_meas_eq_taylor_expanded}
\end{equation}
Evaluating the integral gives
\begin{equation}
    \Delta v_{jk}(\skycoord_0(t), t) = S_0 B_{jk}(\skycoord_0(t)) e^{2\pi i \skycoord_0(t) \cdot \bm{u}_{jk}} \sinc \left( \pi \Delta t \, \dot{\skycoord}_0(t) \cdot \bm{u}_{jk}\right).
\end{equation}

As in \S\ref{s:freq_decorr}, we can define a decorrelation factor that varies from 0 (no decorrelation) to 1 (complete signal loss). The time decorrelation factor is defined as
\begin{equation}
    D_\text{time}(\Delta t, \dot{\skycoord}_0(t), \bm{u}_{jk}) = 1- \frac{\left| \Delta v_{jk}(\skycoord_0(t), t) \right|}{ \left| \lim_{\Delta t \rightarrow 0} \Delta v_{jk}(\skycoord_0(t), t)\right|}
\label{eq:time_decorr_def}
\end{equation}
and evaluates to
\begin{equation}
D_\text{time}(\Delta t, \dot{\skycoord}_0(t), \bm{u}_{jk}) = 1 - \left| \sinc \left( \pi \Delta t \, \dot{\skycoord}_0(t) \cdot \bm{u}_{jk}\right) \right|.
\label{eq:time_decorr_simple}
\end{equation}

We can evaluate the time derivative $\dot{\skycoord}_0(t)$ explicitly in terms of astrometric coordinates. Letting $\alpha$ denote right ascension (RA) and $\delta$ denote declination (Dec), the first two components of $\dot{\skycoord}_0(t)$, $l_0(t)$ and $m_0(t)$ are given by\footnote{Here we ignore precession and nutation. While these effects are important for precision astrometry, we expect that they have a negligible impact on decorrelation quantification.}
\begin{equation}
    l_0(t) = - \cos \delta \sin [\alpha - \alpha_\text{zen}(t)]
\end{equation}
and
\begin{equation}
    m_0(t) = \cos \delta_\text{zen} \sin \delta - \sin \delta_\text{zen} \cos \delta \cos[\alpha - \alpha_\text{zen}(t)]
\end{equation}
(see Appendix \ref{app:coordinates} and \citealt{Taylor1999}, ch.\ 19). $(\alpha_\text{zen}(t), \delta_\text{zen})$ are the RA/Dec coordinates of zenith at time $t$. $\delta_\text{zen}$ is simply the telescope latitude and is not time-dependent, but the Earth's rotation advances $\alpha_\text{zen}(t)$:
\begin{equation}
\alpha_\text{zen}(t') = \alpha_\text{zen}(t) + (t'-t) \omega,
\end{equation}
where $\omega$ is the angular velocity of the Earth, $7.27 \times 10^{-5}$ rad/s. Plugging this in, we get
\begin{equation}
\begin{split}
    l_0(t') &= - \cos \delta \sin [\alpha - \alpha_\text{zen}(t) - (t'-t)\omega] \\
\end{split}
\label{eq:l_definition}
\end{equation}
and
\begin{equation}
\begin{split}
    m_0(t') &= \cos \delta_\text{zen} \sin \delta - \sin \delta_\text{zen} \cos \delta \cos[\alpha - \alpha_\text{zen}(t) - (t'-t)\omega].
\end{split}
\label{eq:m_definition}
\end{equation}
It follows that the time derivatives, evaluated at $t'=t$, are
\begin{equation}
    \dot{l}_0(t) = \omega \cos \delta \cos[\alpha-\alpha_\text{zen}(t)]
    \label{eq:l_deriv}
\end{equation}
and
\begin{equation}
    \dot{m}_0(t) =- \omega \sin \delta_\text{zen} \cos \delta \sin[\alpha-\alpha_\text{zen}(t)].
    \label{eq:m_deriv}
\end{equation}
If we assume a coplanar array such that $w_{jk} = 0$ for all baselines, then
\begin{equation}
    \dot{\skycoord}_0(t) \cdot \bm{u}_{jk} = \omega \cos \delta \cos[\alpha-\alpha_\text{zen}(t)] u_{jk} - \omega \sin \delta_\text{zen} \cos \delta \sin[\alpha-\alpha_\text{zen}(t)] v_{jk}
\end{equation}
and the decorrelation factor becomes
\begin{equation}
D_\text{time}(\Delta t, \alpha, \delta, \alpha_\text{zen}, \delta_\text{zen}, \bm{u}_{jk}) = 1 - \left| \sinc \left( \pi \Delta t \, \omega \cos \delta \left( \cos[\alpha-\alpha_\text{zen}(t)] u_{jk} - \sin \delta_\text{zen} \cos \delta \sin[\alpha-\alpha_\text{zen}(t)] v_{jk} \right) \right) \right|.
\label{eq:time_decorr}
\end{equation}
Because this expression depends on $\delta_\text{zen}$, the latitude, instruments at different locations will have different time decorrelation profiles across the sky, as well as different optimal mitigation strategies (explored below in \S\ref{s:optimal_phase_center}). 

\begin{figure}
    \centering
    \includegraphics[width=\linewidth]{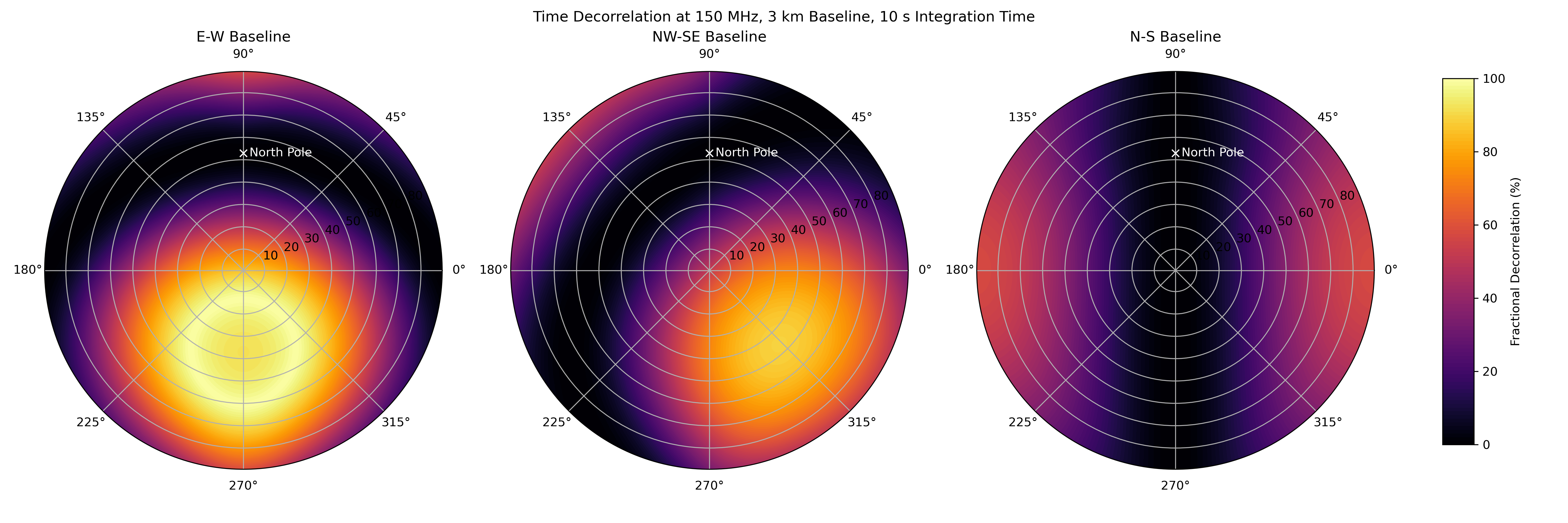}
    \caption{Plots of time decorrelation at 150 MHz as a function of direction on the sky. Here we plot the decorrelation for 3 km baselines with a 10 s integration time. Each plot depicts the entire visible hemisphere horizon-to-horizon, with zenith at the center, and corresponding to an instrument at a latitude of $37^\circ$. The baselines are oriented east-west (left), $45^\circ$ west of north (center), and north-south (right). The east-west baseline is maximally affected by time decorrelation because it is aligned with the average source motion across the visible sky.}
\label{fig:time_decorr}
\end{figure}

Figure \ref{fig:time_decorr} plots time decorrelation for three orientations of a 3 km baseline. The plots correspond to measurements at 150 MHz and with a 10 s integration time, at a latitude of $37^\circ$. The east-west baseline is most sensitive to decorrelation, and sources to the south of zenith are preferentially decorrelated. The north-south baseline is perpendicular to sources' motion across the meridian. However, that baseline nonetheless experiences time decorrelation in directions to the east and west, where the earth's rotation has some nonzero projection in the north-south direction at the telescope location.

\begin{figure}
    \centering
    \includegraphics[width=\linewidth]{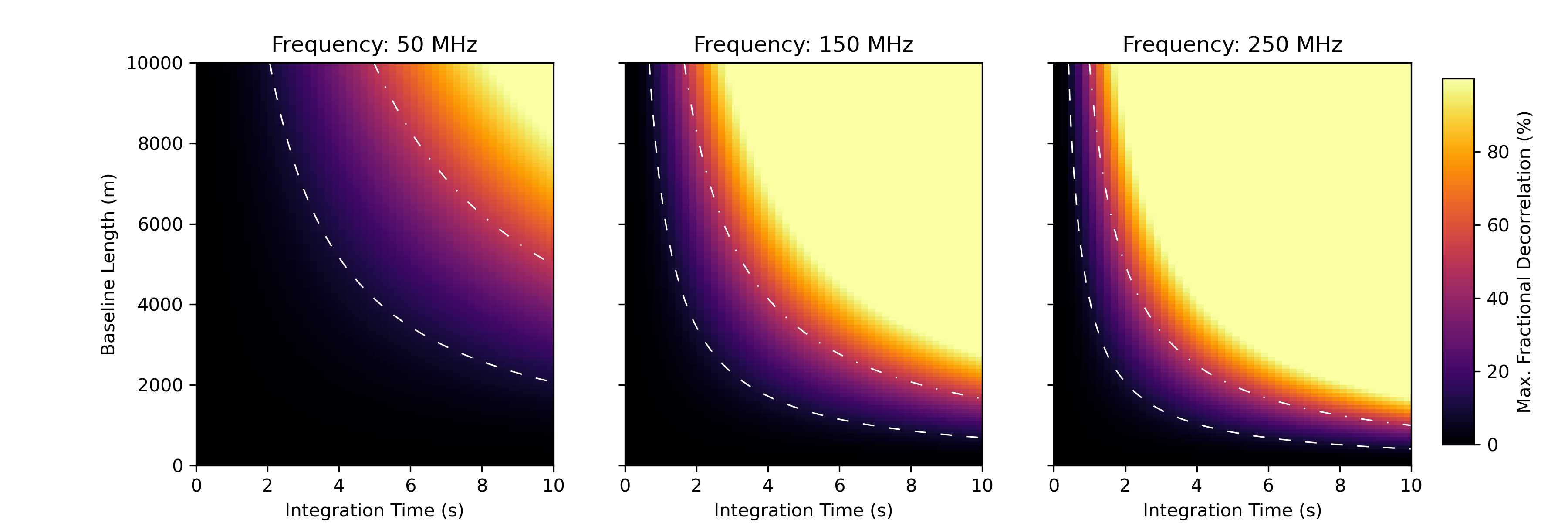}
    \caption{Plots of the maximum time decorrelation, as function of baseline length and integration time. We plot the maximum value across the entire visible sky for a widefield instrument that is sensitive horizon-to-horizon. We plot the result for east-west aligned baselines and assume an instrument latitude of 37$^\circ$. The dashed contour marks 10\% decorrelation and the dash-dotted contour marks 50\% decorrelation.}
\label{fig:max_decorr}
\end{figure}

Figure \ref{fig:max_decorr} plots the maximum time decorrelation for east-west baselines across the entire visible hemisphere. The vertical axes denote baseline length and the horizontal axes correspond to the integration time. We plot three frequencies: 50 MHz, 150 MHz, and 250 MHz. Higher frequencies experience more decorrelation. For a widefield instrument that aims to map the sky horizon-to-horizon, it may be reasonable to impose a threshold on the maximum allowable decorrelation for any baseline and source. That means that, for the maximum baseline length, the integration time must be set to maintain a decorrelation fraction below the desired threshold.

Up to this point, the derivation in this section is analogous to that in \citealt[ch.\ 6]{Taylor1999}, although that derivation treats the \textit{baselines}, not the sky signal, as time-evolving. The treatments are equivalent and depend only on which reference frame is taken to be fixed, but our approach has the advantage that it allows us to safely neglect $w$-terms for most coplanar or near-coplanar arrays. However, to fully extend the derivation to non-coplanar arrays, or arrays with nonzero $w$-terms. For a non-coplanar array, the expression for the time decorrelation is a bit more complicated than that in Equation \ref{eq:time_decorr}. The time derivative of the third component of $\skycoord_0(t)$ is
\begin{equation}
    \left. \frac{d}{dt'} \sqrt{1-l_0^2(t')-m_0^2(t')} \right|_{t'=t} = - \frac{l_0(t)\dot{l}_0(t)+m_0(t)\dot{m}_0(t)}{\sqrt{1-l_0^2(t)-m_0^2(t)}}.
\end{equation}
It follows that
\begin{equation}
\begin{split}
    &\dot{\skycoord}_0(t) \cdot \bm{u}_{jk} =\\
    &\omega \cos \delta \cos[\alpha-\alpha_\text{zen}(t)] u_{jk} \\
    & - \omega \sin \delta_\text{zen} \cos \delta \sin[\alpha-\alpha_\text{zen}(t)] v_{jk}\\
    & + \frac{\omega \cos \delta \sin[\alpha-\alpha_\text{zen}(t)] \left( \cos \delta \cos[\alpha-\alpha_\text{zen}(t)] + \cos \delta_\text{zen} \sin \delta_\text{zen} \sin \delta - \sin^2 \delta_\text{zen} \cos \delta \cos[\alpha-\alpha_\text{zen}(t)] \right)}{\sqrt{1 - \cos^2 \delta \sin^2 [\alpha-\alpha_\text{zen}(t)] - \left( \cos \delta_\text{zen} \sin \delta - \sin \delta_\text{zen} \cos \delta \cos[\alpha - \alpha_\text{zen}(t)] \right)^2}} w_{jk}.
\end{split}
\end{equation}
Plugging this unwieldy expression into Equation \ref{eq:time_decorr_simple} would give the time decorrelation accounting for w-terms.

As in \S\ref{s:freq_decorr}, this derivation focuses on the direction-dependent decorrelation fraction, not the total decorrelation affecting a visibility. Estimating the latter requires a good model of the sky signal and beam and is generally not necessary for any image-based analyses, for which we care about the fidelity of the reconstructed image in each direction.

\subsection{Fringe Stopping}

Much like with bandwidth smearing and delay tracking (see above in \S\ref{s:freq_decorr}), fringe stopping can adjust the phase of measured visibilities at some fast time cadence in order to mitigate time decorrelation in a preferred direction. For a widefield instrument, fringe stopping can reduce but cannot eliminate time decorrelation because sources in different directions experience different time evolution.

Updating Equation \ref{eq:time_decorr_meas_eq} to include the phase term from Equation \ref{eq:phasing}, we get that
\begin{equation}
    v_{jk}(t) = \frac{1}{\Delta t} \int d\Omega \, B_{jk}(\skycoord) e^{2\pi i \skycoord \cdot \bm{u}_{jk}}  \int_{t-\Delta t/2}^{t+\Delta t/2} dt' \, S(\skycoord, t') e^{2\pi i \phi_{jk}(t')}.
\end{equation}
If we once again consider the contribution of a single source, assume negligible beam variation across the integration time, and approximate the time variation with its Taylor expansion, Equation \ref{eq:time_decorr_meas_eq_taylor_expanded} becomes
\begin{equation}
    \Delta v_{jk}(\skycoord_0(t), t) = \frac{S_0}{\Delta t} B_{jk}(\skycoord_0(t)) e^{2\pi i \skycoord_0(t) \cdot \bm{u}_{jk}} \int_{t-\Delta t/2}^{t+\Delta t/2} dt' \, e^{2\pi i \left[(t'-t)\dot{\skycoord}_0(t) \cdot \bm{u}_{jk} + \phi_{jk}(t') \right]}.
\end{equation}

For a target direction of interest, or phase center, $\skycoord_\text{pc}$, time decorrelation can be eliminated by setting\footnote{Here we have taken a conservative approach in which the phase term cancels only the time-dependent component of $l_0(t')$ and $m_0(t')$. This means that $l=m=0$ still corresponds to zenith; we have not redefined the coordinate system with respect to the phase center. It is common to include an additional factor in the phase term to shift the origin of the $(l, m)$ coordinate system to the phase center. This can simplify downstream analysis when the phase center aligns with the center of the telescope's field of view. In this treatment, we relax that assumption in order to more freely choose an optimal phase center (see below in \S\ref{s:optimal_phase_center}). We emphasize that the phase center is not necessarily analogous to either the coordinate system origin, the center of the field of view, or the pointing center.}
\begin{equation}
    \phi_{jk}(t') = -(t'-t)\dot{\skycoord}_\text{pc}(t) \cdot \bm{u}_{jk}.
\label{eq:time_phase_term}
\end{equation}
The time decorrelation factor then becomes
\begin{equation}
D_\text{time}(\Delta t, \dot{\skycoord}_0(t), \bm{u}_{jk}) = 1 - \left| \sinc \left( \pi \Delta t \, \left[ \dot{\skycoord}_0(t) - \dot{\skycoord}_\text{pc}(t) \right] \cdot \bm{u}_{jk}\right) \right|.
\label{eq:time_decorr_phase_tracking}
\end{equation}
The result is that sources in direction $\skycoord_\text{pc}$ do not decorrelate across arbitrarily long time integrations. Sources away from that direction will decorrelate, with the decorrelation factor depending on the on the distance from the phase center and the geometry of the Earth's rotation.

Rewriting Equation \ref{eq:time_decorr_phase_tracking} in terms of astronomical coordinates, and assuming a coplanar array with no $w$-terms, gives
\begin{equation}
\begin{split}
    D_\text{time}(\Delta t,\bm{u}_{jk}, \alpha, \delta) = 1- &\left| \sinc \left[ \Delta t \pi \omega \left( \cos \delta \cos[\alpha-\alpha_\text{zen}(t)] u_{jk}+\sin \delta_\text{zen} \cos \delta \sin[\alpha-\alpha_\text{zen}(t)] v_{jk} \right. \right. \right. \\
    & \left. \left. \left. - \cos \delta_\text{pc} \cos[\alpha_\text{pc}-\alpha_\text{zen}(t)] u_{jk} - \sin \delta_\text{zen} \cos \delta_\text{pc} \sin[\alpha_\text{pc}-\alpha_\text{zen}(t)] v_{jk}\right) \right] \right|,
\end{split}
\end{equation}
where $\alpha_\text{pc}$ and $\delta_\text{pc}$ are the RA and Dec.\ coordinates of the phase center, respectively.

\begin{figure}
    \centering
    \includegraphics[width=\linewidth]{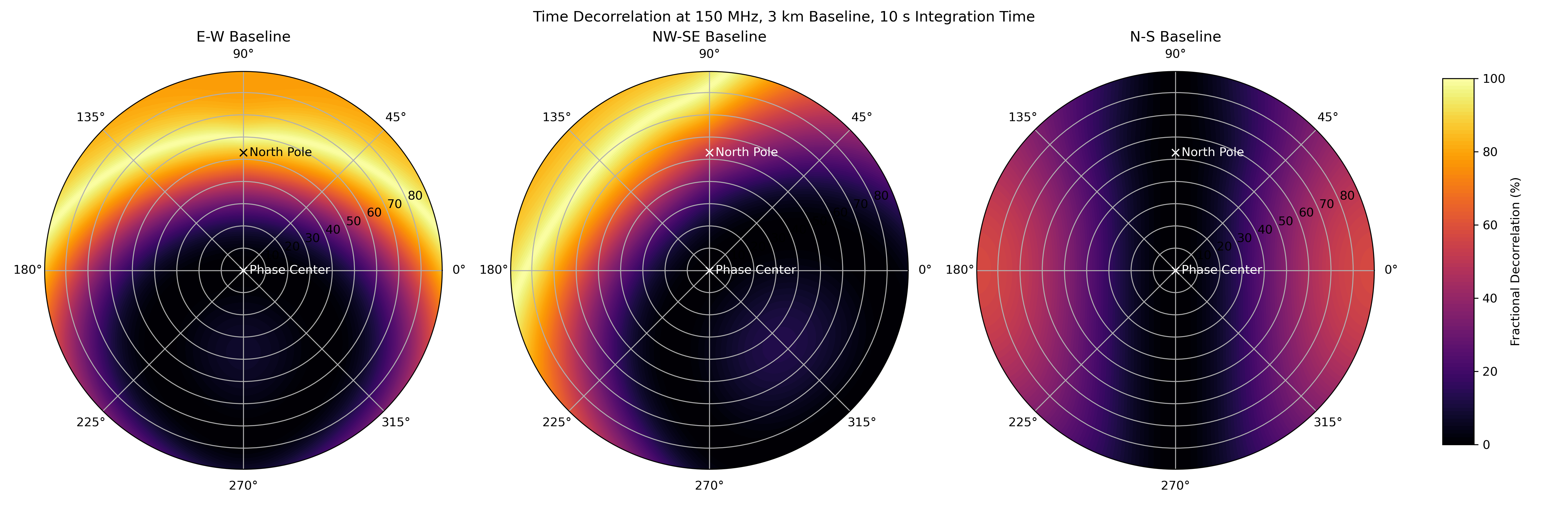}
    \caption{Here we replicate Figure \ref{fig:time_decorr} with the inclusion of fringe stopping, setting the phase center to zenith. We assume fringe stopping is applied at an arbitrarily fast time cadence. Time decorrelation is completely eliminated at the phase center because the applied phase term compensates for that position's motion across the sky. Time decorrelation persists away from the phase center because of differences in the projected source motion for sources in different directions. Because the phase center is on the meridian, fringe stopping does not affect the north-south aligned baseline.}
\label{fig:time_decorr_phasing}
\end{figure}

Figure \ref{fig:time_decorr_phasing} once again plots the direction-dependent time decorrelation presented in Figure \ref{fig:time_decorr} but now includes fringe stopping with a phase center equal to zenith. Fringe stopping eliminates time decorrelation for sources at the phase center.

Here we have assumed that fringe stopping occurs at an arbitrarily fast time cadence. In practice, the phase term is applied at some fast but finite cadence. We define the fringe stopping time scale as $\Delta t/N$, such that there are $N$ discrete phase terms for each time integration $\Delta t$. We then get that
\begin{equation}
    v_{jk}(t) = \frac{1}{\Delta t} \sum_{n=-(N-1)/2}^{(N-1)/2} e^{2 \pi i \phi_{jk}(n)} \int d\Omega \, B_{jk}(\skycoord) e^{2\pi i \skycoord \cdot \bm{u}_{jk}}  \int_{t+\frac{n \Delta t}{N}-\frac{\Delta t}{2N}}^{t+\frac{n \Delta t}{N}+\frac{\Delta t}{2N}} dt' \, S(\skycoord, t'),
\end{equation}
where
\begin{equation}
    \phi_{jk}(n) = -\frac{n\Delta t}{N} \dot{\skycoord}_\text{pc}(t) \cdot \bm{u}_{jk}.
\end{equation}
The decorrelation factor then becomes
\begin{equation}
D_\text{time}(\Delta t, \dot{\skycoord}_0(t), \bm{u}_{jk}, N) = 1 - \frac{1}{N} \left| \sum_{n=-(N-1)/2}^{(N-1)/2} e^{2 \pi i \frac{n \Delta t}{N} \left[ \dot{\skycoord}_0(t) - \dot{\skycoord}_\text{pc}(t) \right]} \right| \left| \sinc \left( \frac{\pi \Delta t}{N} \dot{\skycoord}_0(t) \cdot \bm{u}_{jk}\right) \right|,
\label{eq:time_decorr_finite}
\end{equation}
which converges to Equation \ref{eq:time_decorr_phase_tracking} in the limit that $N\rightarrow \infty$.

\subsection{Deriving an Optimal Phase Center for Fringe Stopping of Widefield Observations}
\label{s:optimal_phase_center}

Widefield observations do not have a single direction of interest that can be defined as the phase center. Instead, we can consider defining the phase center to minimize the average decorrelation across the entire field of view. Naively, one might expect the optimal phase center to be at the center of the field of view, or pointing center. However, due to the geometry of the Earth's rotation, we find that the optimal phase center for a widefield instrument differs from the center of the field of view.

For example, Figure \ref{fig:time_decorr_phasing} shows that, for an instrument at a latitude of $37^\circ$, fringe stopping to a phase center at zenith produces an asymmetrical decorrelation pattern. Decorrelation occurs preferentially towards the north. Shifting the phase center to the north can compensate for this asymmetry. For a widefield instrument, this shift can preserve valuable signal from sources near the celestial poles.

To derive an optimal phase center, we assume continuous fringe stopping at an arbitrarily fast cadence, such that the decorrelation factor is given by Equation \ref{eq:time_decorr_phase_tracking}. Minimizing $D_\text{time}$ is equivalent to minimizing the absolute value of the argument of the sinc function. Our aim is to minimize the average decorrelation across the field of view; we assume that the minimizing the average magnitude of the argument offers a reasonable approximation. We then get that the value of $\phi_{jk}(t')$ that minimizes the average decorrelation is given by
\begin{equation}
    \phi_{jk}(t') = \frac{-(t'-t)\int d\Omega \,  \dot{\hat{\boldsymbol{n}}}\cdot \boldsymbol{u}_{jk}}{\int d\Omega}.
\label{eq:arg_avg}
\end{equation}
Here the denominator is just the total area of the field of view.

Assuming a coplanar array and neglecting $w$-terms, this becomes
\begin{equation}
    \phi_{jk}(t') = -\frac{(t'-t)}{\int d\Omega} \int d\Omega \,  \left( \dot{l}u_{jk} + \dot{m} v_{jk} \right).
\end{equation}
This is equivalent to phasing to a phase center with time derivatives given by
\begin{equation}
\dot{l}_\text{pc} = \frac{\int d\Omega \, \dot{l}}{\int d\Omega}
\end{equation}
and
\begin{equation}
\dot{m}_\text{pc} = \frac{\int d\Omega \, \dot{m}}{\int d\Omega}.
\end{equation}
This derivation started from $\phi_{jk}(t)$, a fully general, per-baseline phase term. It is therefore highly advantageous, and not initially obvious, that the optimal phase term can be described by a physical phase center on the sky. This means that typical instruments that perform fringe stopping can adopt the optimal phase center without any other change to the signal processing architecture. Optimal fringe stopping consists of a per-antenna phase term at fast time cadence and need not be applied per-baseline, which would be computationally prohibitive.

Here $d \Omega$ is just the area element on the unit sphere, given by\footnote{Here the area element includes a cosine, not sine, term, owing to the fact that $\delta$ is defined to be zero at the horizon and increases to the north. This is in contrast to the usual spherical coordinate polar angle, which is defined to be zero at the pole.}
\begin{equation}
    d \Omega = \cos \delta \, d\alpha \, d\delta.
\end{equation} Plugging this in and defining the time derivates from Equations \ref{eq:l_deriv} and \ref{eq:m_deriv}, this becomes
\begin{equation}
    \cos \delta_\text{pc} \cos[\alpha_\text{pc}-\alpha_\text{zen}(t)] = \frac{\int d\alpha \int d\delta \cos^2 \delta \cos[\alpha-\alpha_\text{zen}(t)]}{\int d\alpha \int d\delta \cos \delta} 
\end{equation}
and
\begin{equation}
    \cos \delta_\text{pc} \sin[\alpha_\text{pc}-\alpha_\text{zen}(t)] = \frac{\int d\alpha \int d\delta \cos^2 \delta \sin[\alpha-\alpha_\text{zen}(t)]}{\int d\alpha \int d\delta \cos \delta},
\end{equation}
where the limits of integration are defined by the field of view.

If the field of view is symmetric about the meridian, the integral $\int d\alpha \sin[\alpha-\alpha_\text{zen}(t)]=0$ and $\alpha_\text{pc} = \alpha_\text{zen}$; in other words, the optimal phase center is along the meridian. The declination of the phase center is then given by
\begin{equation}
    \delta_\text{pc} = \cos^{-1} \left( \frac{\int d\alpha \int d\delta \cos^2 \delta \cos[\alpha-\alpha_\text{zen}(t)]}{\int d\alpha \int d\delta \cos \delta} \right).
\end{equation}

\begin{figure}
    \centering
    \includegraphics[width=\linewidth]{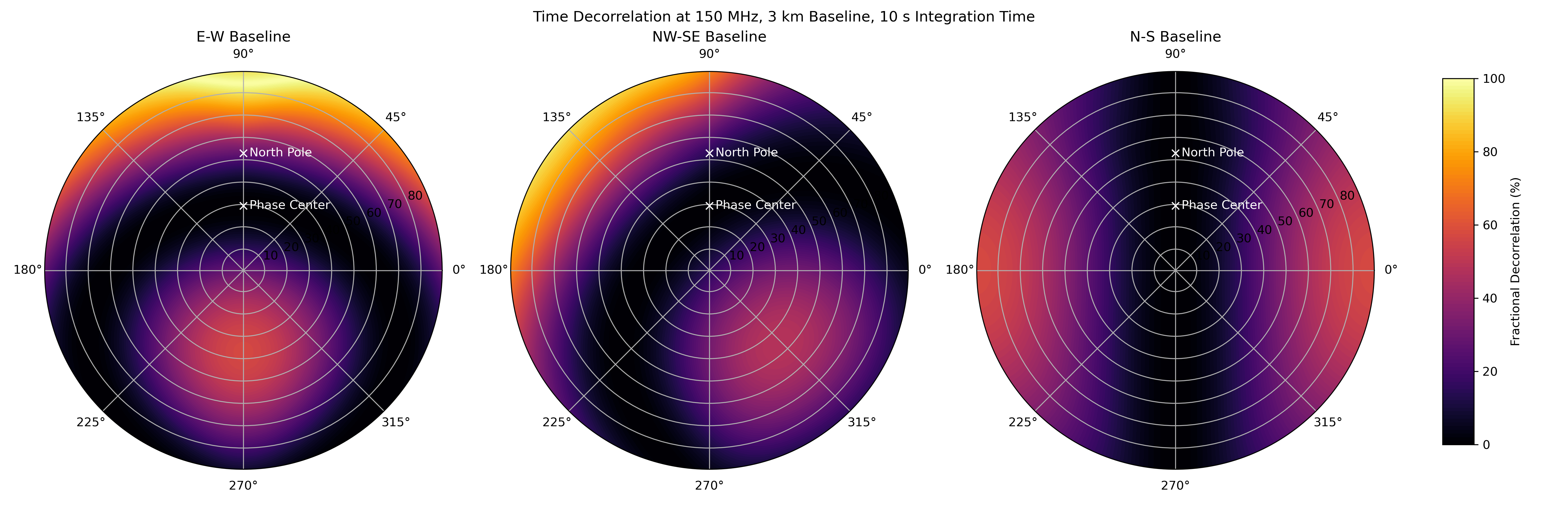}
    \caption{Time decorrelation with fringe stopping, using the same parameters as in Figures \ref{fig:time_decorr} and \ref{fig:time_decorr_phasing} but now setting the phase center to a declination of $66.45^\circ$. Compared to Figure \ref{fig:time_decorr_phasing}, shifting the phase center to the north balances the asymmetrical decorrelation profile, as the decorrelation level is reduced in the north and increased in the south. The off-zenith phase center reduces the average decorrelation across the entire hemisphere, allowing a widefield instrument to recover more signal with no additional cost in data volume or signal processing complexity.}
\label{fig:time_decorr_phasing_optimal}
\end{figure}

Evaluating this expression numerically, and taking the integral over the entire horizon-to-horizon hemisphere for an instrument at a latitude of $37^\circ$, gives $\delta_\text{pc}=66.45^\circ$. According to this calculation, the optimal phase center is approximately $30^\circ$ to the north of zenith, far from the center of the field of view. Figure \ref{fig:time_decorr_phasing_optimal} plots the resulting time decorrelation. 

\begin{figure}
    \centering
    \includegraphics[width=\linewidth]{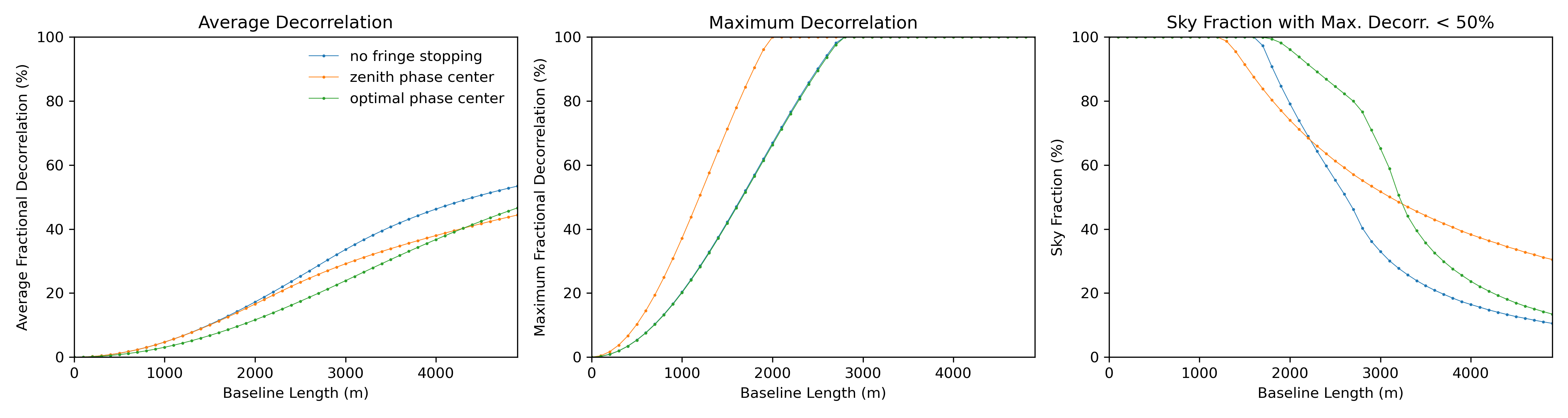}
    \caption{Comparison of the decorrelation statistics for a widefield telescope at 150 MHz. We once again assume a 10 s integration time and a latitude of $37^\circ$. The blue lines correspond to the case of no fringe stopping, the orange fringe stops with a phase center at zenith, and the green fringe stops to the optimal phase center at a declination of 66.45$^\circ$. \textit{Left:} The average decorrelation for all baseline orientations and directions. For moderate baseline lengths, the optimal phase center reduces the average decorrelation, but this breaks down for long baselines that can fully decorrelate. \textit{Center:} The maximum decorrelation across all baselines orientations and directions. Values of 100\% indicate that some signals may fully decorrelate. The maximum decorrelation is nearly identical for the cases in which no fringe stopping is performed and when the optimal phase center is used. \textit{Right:} The fraction of the visible hemisphere where the maximum decorrelation is $< 50\%$.}
\label{fig:phasing_comparison}
\end{figure}

Figure \ref{fig:phasing_comparison} plots the impact of shifting the phase center on the average and maximum decorrelation as a function of baseline length, and on the fraction of the visible hemisphere that has less than 50\% decorrelation across all baselines. For moderate baselines lengths, such that no baselines experience full decorrelation in any direction, the optimal phase center reduces the average decorrelation, as expected. It also increases the area of the sky measurable with a maximum decorrelation, across all directions and baseline orientations, of 50\%. However, at very long baselines, visibilities experience multiple phase wraps within the integration time, and our assumption that minimizing the argument of the sinc function from Equation \ref{eq:time_decorr_phase_tracking} minimizes the average decorrelation is no longer valid.

\begin{figure}
    \centering
    \includegraphics[width=0.5\linewidth]{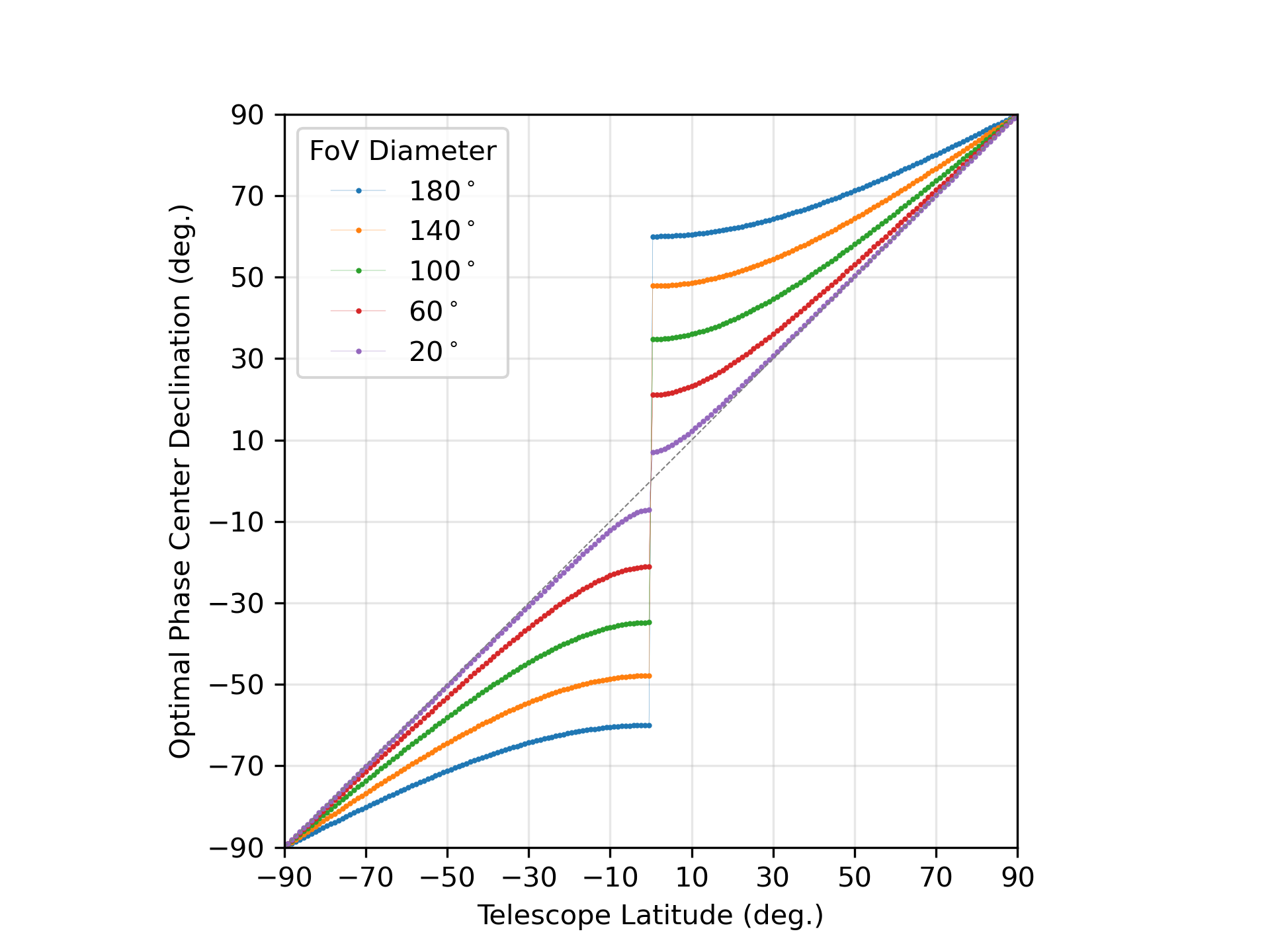}
    \caption{Plot of the optimal phase center as a function of telescope latitude, for a zenith-pointed drift scan instrument. The optimal phase center is along the meridian, with a declination plotted here. The blue points correspond to an instrument that images horizon-to-horizon, and we optimize the average imaging performance across the entire hemisphere. The other colors correspond to more limited fields of view, still assuming a circular beam centered at zenith. The dashed grey line indicates the 1-to-1 line, showing that the optimal phase center coincides with zenith only at the poles.}
\label{fig:phase_centers}
\end{figure}

Figure \ref{fig:phase_centers} plots the declination of the optimal phase center as a function of instrument latitude, for zenith-pointed drift scan instruments with circular fields of view. We find that the optimal phase center is never on the celestial equator, even for a telescope located at the equator. For a truly widefield telescope that images horizon-to-horizon, the optimal phase center is never within $60^\circ$ of the celestial equator. This is because the apparent source motion is maximal for sources along the celestial equator; phasing to those sources overcompensates for the motion of off-axis sources, leading to decorrelation near the horizon. However, as expected, the optimal phase center approaches zenith for telescopes with narrow fields of view.

This approach to calculating the optimal phase center is just one of several possible approaches. Other methods could maximize the area of the visible sky with an average or maximum decorrelation fraction below a specified threshold. One could also weight the average in Figure \ref{eq:arg_avg} by a model of the beam amplitude.

\section{Combined Impact of Bandpass Smearing and Time Decorrelation}
\label{s:time_and_freq_decorr}

This section combines \S\ref{s:freq_decorr} and \S\ref{s:time_decorr}, exploring the joint impact of time decorrelation and bandwidth smearing.

\subsection{Quantifying Combined Bandpass Smearing and Time Decorrelation}

From Equation \ref{eq:meas_eq_integrated},
\begin{equation}
    v_{jk}(f, t) = \frac{1}{\Delta f \Delta t} \int d\Omega \int_{f-\Delta f/2}^{f+\Delta f/2} df'  \, B_{jk}(\skycoord, f') e^{2\pi i \skycoord \cdot \bm{u}_{jk}(f')}  \int_{t-\Delta t/2}^{t+\Delta t/2} dt' \, S(\skycoord, f', t').
\end{equation}
Here we retain the averages over both time and frequency. Following the procedure in \S\ref{s:time_decorr}, we consider the contribution from a single point source at location $\skycoord_0$. We assume that the source flux density $S_0$ does not vary appreciably over the frequency interval $\Delta f$; we further assume that the beam variation is negligible over that frequency interval and over the time integration interval $\Delta t$. It follows that the contribution to the visibility from that source is
\begin{equation}
    \Delta v_{jk}(\skycoord_0(t), f, t) = \frac{1}{\Delta f \Delta t} S_0(f) B_{jk}(\skycoord_0(t), f) \int_{f-\Delta f/2}^{f+\Delta f/2} df'    \int_{t-\Delta t/2}^{t+\Delta t/2} dt' \, e^{2\pi i \skycoord_0(t') \cdot \bm{u}_{jk}(f')}.
\end{equation}

We solve the frequency integral first. From Equation \ref{eq:bl_freq_dependence}, we get
\begin{equation}
    \Delta v_{jk}(\skycoord_0(t), f, t) = \frac{1}{\Delta f \Delta t} S_0(f) B_{jk}(\skycoord_0(t), f) \int_{t-\Delta t/2}^{t+\Delta t/2} dt' \int_{f-\Delta f/2}^{f+\Delta f/2} df' \, e^{2\pi i \frac{f'}{f} \skycoord_0(t') \cdot \bm{u}_{jk}(f)}.
\end{equation}
Evaluating the integral gives
\begin{equation}
    \Delta v_{jk}(\skycoord_0(t), f, t) = \frac{1}{\Delta t} S_0(f) B_{jk}(\skycoord_0(t), f) \int_{t-\Delta t/2}^{t+\Delta t/2} dt' \, e^{2\pi i\skycoord_0(t') \cdot \bm{u}_{jk}(f)} \sinc \left[ \pi \frac{\Delta f}{f} \skycoord_0(t') \cdot \bm{u}_{jk}(f) \right].
\label{eq:joint_time_freq_vis_integral}
\end{equation}

At this stage, we can make the approximation that the value of the sinc function varies negligibly over the interval $\Delta t$, a valid assumption when $\Delta f \ll f$ (Appendix \ref{app:joint_decorr_exact} relaxes this assumption). This means that we can remove the sinc function from the integral:
\begin{equation}
    \Delta v_{jk}(\skycoord_0(t), f, t) = \frac{1}{\Delta t} S_0(f) B_{jk}(\skycoord_0(t), f) \sinc \left[ \pi \frac{\Delta f}{f} \skycoord_0(t) \cdot \bm{u}_{jk}(f) \right] \int_{t-\Delta t/2}^{t+\Delta t/2} dt' \, e^{2\pi i\skycoord_0(t') \cdot \bm{u}_{jk}(f)} .
\end{equation}
Taylor expanding $\skycoord_0(t')$, as in Equation \ref{eq:taylor_exp}, we get
\begin{equation}
    \Delta v_{jk}(\skycoord_0(t), f, t) = \frac{1}{\Delta t} S_0(f) B_{jk}(\skycoord_0(t), f) e^{2\pi i\skycoord_0(t) \cdot \bm{u}_{jk}(f)} \sinc \left[ \pi \frac{\Delta f}{f} \skycoord_0(t) \cdot \bm{u}_{jk}(f) \right] \int_{t-\Delta t/2}^{t+\Delta t/2} dt' \, e^{2\pi i (t'-t) \dot \skycoord_0(t) \cdot \bm{u}_{jk}(f)},
\end{equation}
and evaluating the integral gives
\begin{equation}
    \Delta v_{jk}(\skycoord_0(t), f, t) = S_0(f) B_{jk}(\skycoord_0(t), f) e^{2\pi i\skycoord_0(t) \cdot \bm{u}_{jk}(f)} \sinc \left[ \pi \frac{\Delta f}{f} \skycoord_0(t) \cdot \bm{u}_{jk}(f) \right] \sinc \left[ \pi \Delta t \, \dot \skycoord_0(t) \cdot \bm{u}_{jk}(f) \right].
\label{eq:vis_component_combined}
\end{equation}
The result is a visibility component that takes the form of the product of two sinc functions. This recovers the expression found in the literature (see, for example, \citealt{Smirnov2011}). The time derivative $\dot \skycoord_0(t)$ can be expressed explicitly in terms of sky coordinates as in Section \ref{s:time_decorr_derivation}.

We define a joint frequency and time decorrelation factor as
\begin{equation}
    D \left(\Delta f, \Delta t, \skycoord_0(t), \dot{\skycoord}_0(t), \bm{u}_{jk} \right) = 1- \frac{\left| \Delta v_{jk}(\skycoord_0(t), f, t) \right|}{ \left| \lim_{\Delta f \rightarrow 0} \lim_{\Delta t \rightarrow 0} \Delta v_{jk}(\skycoord_0(t), f, t)\right|},
\end{equation}
equal to
\begin{equation}
    D \left(\Delta f, \Delta t, \skycoord_0(t), \dot{\skycoord}_0(t), \bm{u}_{jk} \right) = 1 - \left| \sinc \left[ \pi \frac{\Delta f}{f} \skycoord_0(t) \cdot \bm{u}_{jk}(f) \right] \sinc \left[ \pi \Delta t \, \dot \skycoord_0(t) \cdot \bm{u}_{jk}(f) \right] \right|
\end{equation}
or
\begin{equation}
    D \left(\Delta f, \Delta t, \skycoord_0(t), \dot{\skycoord}_0(t), \bm{u}_{jk} \right) = 1 - \left[1-D_\text{freq}\left(\Delta f, \skycoord_0(t), \bm{u}_{jk} \right) \right]\left[1-D_\text{time}\left(\Delta t, \dot{\skycoord}_0(t), \bm{u}_{jk} \right) \right].
\end{equation}

\begin{figure}
    \centering
    \includegraphics[width=\linewidth]{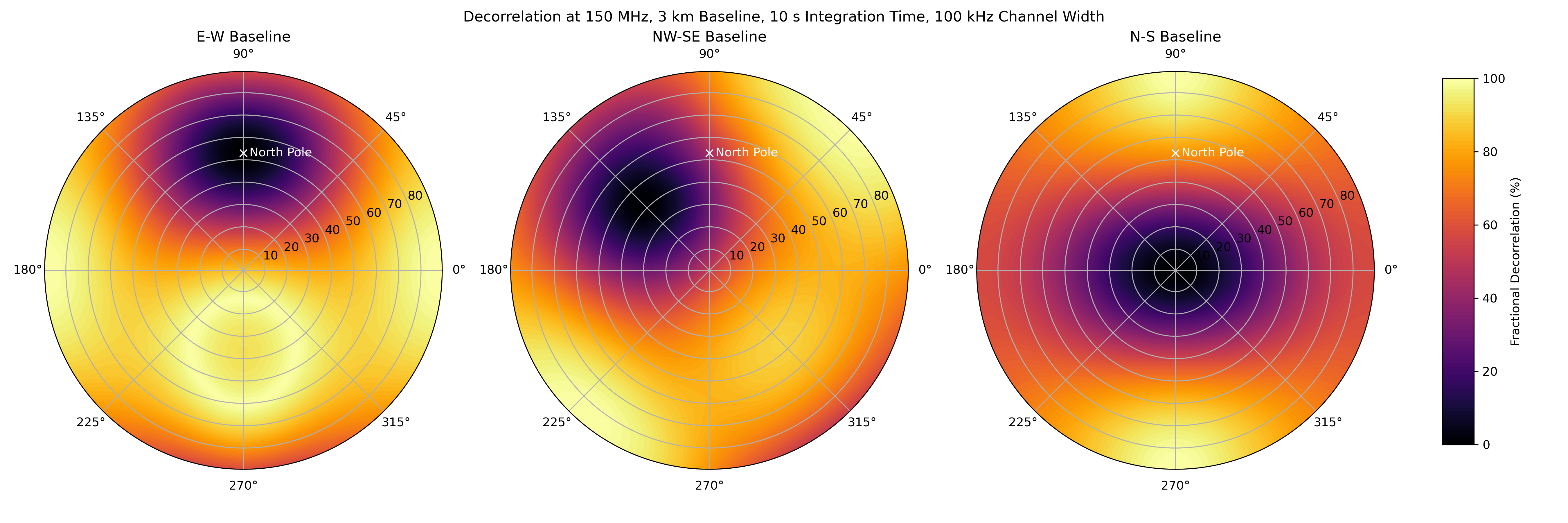}
    \caption{Decorrelation from the combined effects of bandwidth smearing and time decorrelation. Here we assume 3 km baselines at 150 MHz, $\Delta t = 10$ s, and $\Delta f = 100$ kHz. The telescope is at a latitude of $37^\circ$, and we have not applied delay tracking or fringe stopping.}
\label{fig:total_decorr}
\end{figure}

Figure \ref{fig:total_decorr} plots the widefield decorrelation from the combined effects of bandwidth smearing and time decorrelation, using an integration time of 10 s and a frequency channel width of 100 kHz. The plots correspond to an instrument operating at 150 MHz and located at a latitude of $37^\circ$.

\subsection{Simultaneous Phase Tracking and Fringe Stopping}
\label{s:simultaneous_phasing}

We can implement simultaneous phase tracking, for mitigating decorrelation from bandwidth smearing, and fringe stopping, for mitigating time decorrelation, by combining the phase terms from Equations \ref{eq:freq_phase_term} and \ref{eq:time_phase_term}: 
\begin{equation}
    \phi_{jk}(f', t') = -\frac{f'}{f} \skycoord_\text{pc}(t) \cdot \bm{u}_{jk}(f) -(t'-t)\dot{\skycoord}_\text{pc}(t) \cdot \bm{u}_{jk}.
\end{equation}
However, this obfuscates that the phase center need not be the same for each. As we've shown in \S\ref{s:optimal_phase_center}, for a widefield observation, the optimal phase center for fringe stopping often differs from the center of the field of view. This is not the case when compensating for bandwidth smearing with phase tracking: the phase center should generally be set to the center of the field of view. It is therefore more optimal to use separate phase centers:
\begin{equation}
    \phi_{jk}(f', t') = -\frac{f'}{f} \skycoord_\text{pc}^\text{freq}(t) \cdot \bm{u}_{jk}(f) -(t'-t)\dot{\skycoord}_\text{pc}^\text{time}(t) \cdot \bm{u}_{jk},
\end{equation}
where $\skycoord_\text{pc}^\text{freq}$ is the phase tracking phase center and $\skycoord_\text{pc}^\text{time}$ is the fringe stopping phase center.

\begin{figure}
    \centering
    \includegraphics[width=\linewidth]{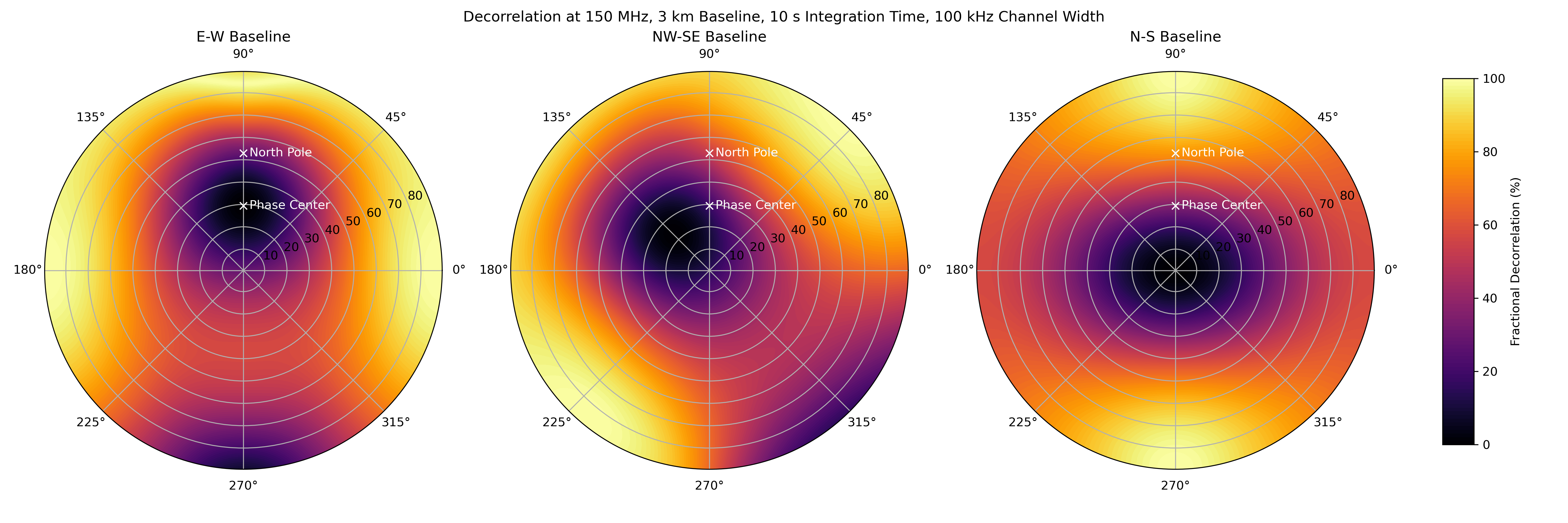}
    \caption{As in Figure \ref{fig:total_decorr}, we plot the combined effects of bandwidth smearing and time decorrelation, but now include fringe stopping to the labeled phase center (at a declination of $66.45^\circ$). The delay tracking phase center is zenith.}
\label{fig:total_decorr_phased}
\end{figure}

\begin{figure}
    \centering
    \includegraphics[width=\linewidth]{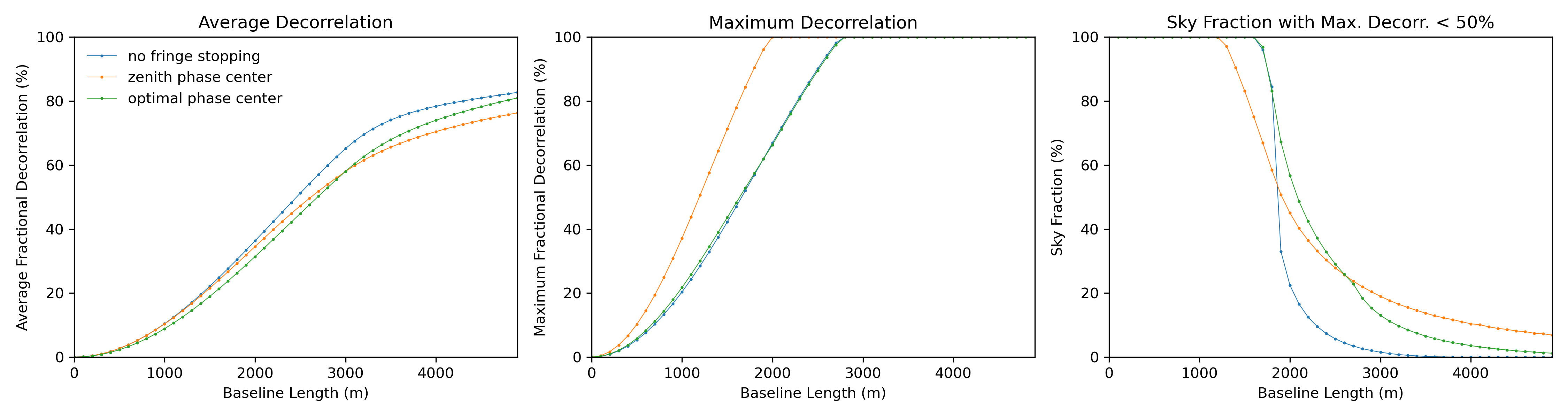}
    \caption{Comparison of decorrelation statistics with different fringe stopping approaches. This figure is identical to Figure \ref{fig:phasing_comparison} but taking into account the impact of bandwidth smearing, with a channel width of 100 kHz. The blue lines correspond to the case of no fringe stopping, the orange fringe stops with a phase center at zenith, and the green fringe stops to the optimal phase center. All trials have a delay tracking phase center of zenith.}
\label{fig:phasing_comparison_time_and_freq}
\end{figure}

Figure \ref{fig:total_decorr_phased} updates Figure \ref{fig:total_decorr} with fringe stopping, using the phase center calculated in \S\ref{s:optimal_phase_center}. The labeled phase center is $\skycoord_\text{pc}^\text{time}$, the fringe stopping phase center, and the delay tracking phase center $\skycoord_\text{pc}^\text{freq}$ is zenith. Due to bandwidth smearing, decorrelation is not eliminated at $\skycoord_\text{pc}^\text{time}$. However, our use of two distinct phase centers reduces the average decorrelation across the hemisphere. Figure \ref{fig:phasing_comparison_time_and_freq} updates Figure \ref{fig:phasing_comparison} with the inclusion of bandwith smearing effects, for a channel width of 100 kHz.

\section{Discussion}

Radio interferometry can now support larger arrays than ever before, but the size of these instruments continues to be limited by processing capabilities for their enormous data volumes. The simplest way to limit this data volume is to average data in time and frequency; the extend to which this can be done is determined by the decorrelation fraction from the combined effects of bandwidth smearing and time decorrelation. Fully enabling the capabilities of an array---maximizing its sensitivity and imaging resolution across as large an area of the sky as possible---requires keeping the decorrelation fraction low across all baselines and across the entire field of view.

Determining the allowable time resolution and frequency channel width for an interferometric array requires accurate simulations of decorrelation, as presented in this paper. These calculations can help determine the data rate for a new or proposed instrument. They can also contribute to evaluating the impact of baseline-dependent averaging in time, frequency, or both. Baseline-dependent averaging preserves higher resolution for long baselines that are more susceptible to decorrelation.

Delay tracking and fringe stopping are commonly used approaches to mitigating decorrelation, with the limitation that each eliminate decorrelation only in a preferred direction, or phase center. In the widefield limit, the challenge becomes minimizing decorrelation across the entire field of view. While naively one might expect this to be accomplished by setting the phase center to the center of the field of view, or pointing center, direction-dependent and asymmetrical decorrelation profiles mean that the optimal phase center often differs from the pointing center. \S\ref{s:optimal_phase_center} derives the optimal phase center for fringe stopping, and Figure \ref{fig:phase_centers} plots the optimal phase centers for zenith-pointing observations with circular beams. As we discuss in \S\ref{s:simultaneous_phasing}, the phase center need not be the same for fringe stopping and delay tracking, and optimal results often employ different phase centers for each. For a zenith-pointed observation with a symmetric beam pattern, the optimal delay tracking phase center is zenith. We note that, for off-axis observations, the optimal delay tracking phase center may differ from either zenith or the pointing center. Future work could extend the calculation in \S\ref{s:optimal_phase_center} to evaluate the optimal phase center for delay tracking with instruments with arbitrarily complex off-axis beams.

Delay tracking and fringe stopping need not be implemented across very fine frequency channels or at very fast time cadence to effectively mitigate decorrelation. However, to quantify the precise decorrelation fraction we cannot assume that these intervals are arbitrarily small. For this reason, we present expressions for the decorrelation fraction for finite delay tracking channel widths (Equation \ref{eq:freq_decorr_finite}) and fringe stopping cadence (Equation \ref{eq:time_decorr_finite}).

Typical expressions for decorrelation fraction use two key approximations: that source motion can be represented by a first-order Taylor expansion in time (see \S\ref{s:time_decorr_derivation}), and that the combined effect of bandpass smearing and time decorrelation can be represented as a product of each (see \S\ref{s:time_and_freq_decorr}). We explore the validity of these assumptions in Appendices \ref{app:time_approx} and \ref{app:joint_decorr_exact}, showing that they are reasonable approximations that typically produce sub-percent levels of fractional error. For very long time integrations, accurate decorrelation calculations may require higher-order terms in the source motion Taylor expansion. For very low frequencies and large channel widths, the decorrelation calculation in Appendix \ref{app:joint_decorr_exact} may be warranted.

Understanding decorrelation is critical for designing arrays, but it also impacts data analysis and simulation fidelity. As radio astronomy increasingly focuses on precision measurement, accurate decorrelation calculations become more crucial. In particular, 21 cm cosmology relies on extremely precise calibration. Typically, this calibration fits the instrument response to simulated visibilities generated with a detailed sky model. Previous work has shown that low-level errors in this sky model can introduce frequency-dependent calibration error \citep{Barry2016, Byrne2019}. As a result, the field has focused on improving sky models (see, for example, \citealt{Carroll2016}, \citealt{Shimwell2017}, \citealt{Eastwood2018}, \citealt{deGasperin2020}, \citealt{Lynch2021}, \citealt{Byrne2021}), developing accurate and efficient instrument simulators [including \textit{pyuvsim} \citep{Lanman2019}, \textit{matvis} \citep{kittiwisit2023}, \textit{fftvis} \citep{cox2025}, \textit{OSKAR}\footnote{\texttt{https://github.com/OxfordSKA/OSKAR}}, and \textit{WODEN}\footnote{\texttt{https://github.com/JLBLine/WODEN}}], and exploring innovative calibration algorithms \citep{Liu2010a, Grobler2018, Dillon2018, Dillon2020, Byrne2021b, Ewall-Wice2022, Sims2022, Byrne2023}. However, despite significant investment in improving simulated visibility fidelity, simulations typically neglect the impact of bandwidth smearing and time decorrelation. Depending on the instrument parameters, these effects could significantly affect the accuracy of simulated visibilities from long baselines. Future work could quantify the impact of these errors on 21 cm cosmology calibration, and advanced simulation packages could incorporate these effects. However, since decorrelation is baseline- and direction-dependent, their inclusion could substantially increase the computational cost of visibility simulation, especially for large and widefield arrays.

Since its inception, radio interferometry has contended with bandwidth smearing and time decorrelation. In the current era, radio astronomy increasingly focuses on widefield measurements (driven by the need for low-frequency observations, for which antennas typically have large fields of view, and fast survey speeds), long baselines (for increased resolution), large arrays with many antenna elements (enabled by low-cost antenna technology and more capable computational tools for correlation and downstream data processing), and detection of low signal-to-noise phenomena. In this context, precisely characterizing and effectively mitigating decorrelation is more important than ever.

\begin{acknowledgements}

R.B.\ received support from the National Science Foundation Award No.\ 2303952. Thank you to Larry D'Addario for helpful discussions during the development of this paper and for comments on early drafts.

\end{acknowledgements}

\appendix

\section{Quantifying Error in the Source Position Taylor Expansion}
\label{app:time_approx}

The second-order Taylor expansion of the time-dependent source position is given by
\begin{equation}
    {\skycoord}_{0}(t') = {\skycoord}_{0}(t)
  + (t' - t)\,{\dot{\skycoord}}_{0}(t) + \frac{1}{2} (t' - t)^2\,{\ddot{\skycoord}}_{0}(t) + \mathcal{O}[(t'-t)^3].
\end{equation}
Here we quantify the error produced by using the first-order approximation presented in \S\ref{s:time_decorr} and Equation \ref{eq:taylor_exp}.

From Equations \ref{eq:l_definition} and \ref{eq:m_definition},
\begin{equation}
    l_0(t') = - \cos \delta \sin [\alpha - \alpha_\text{zen}(t) - (t'-t)\omega] \\
\end{equation}
and
\begin{equation}
    m_0(t') = \cos \delta_\text{zen} \sin \delta - \sin \delta_\text{zen} \cos \delta \cos[\alpha - \alpha_\text{zen}(t) - (t'-t)\omega].
\end{equation}
The second time derivatives, evaluated at $t'=t$, are
\begin{equation}
    \ddot{l}_0(t') = \omega^2 \cos \delta \sin [\alpha - \alpha_\text{zen}(t)] \\
\end{equation}
and
\begin{equation}
    \ddot{m}_0(t') = \omega^2 \sin \delta_\text{zen} \cos \delta \cos[\alpha - \alpha_\text{zen}(t)],
\end{equation}
while the first derivatives are given by Equations \ref{eq:l_deriv} and \ref{eq:m_deriv}.

\begin{figure}
    \centering
    \includegraphics[width=0.5\linewidth]{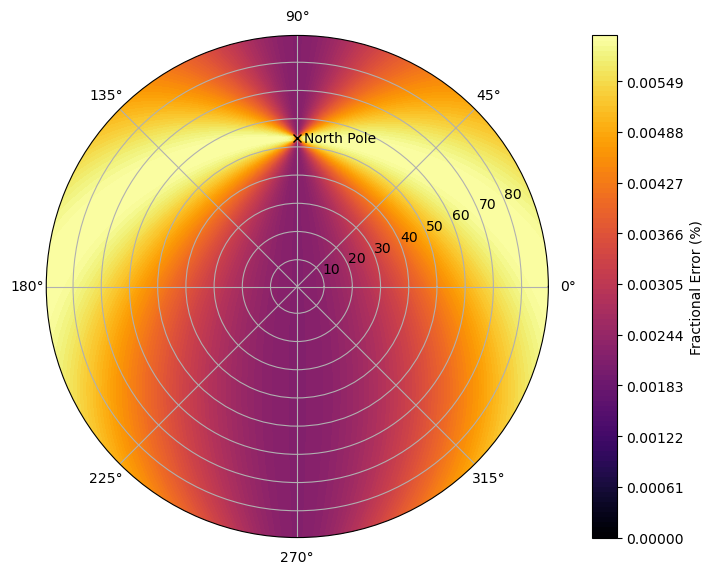}
    \caption{Fractional error in a source's position evolution in 1 s due to the first-order Taylor approximation of source motion. Here we plot the visible hemisphere for an instrument at a latitude of $37^\circ$. The fractional error scales with time: for example, the error in 10 s increases these values by a factor of 10.}
\label{fig:source_loc_approx}
\end{figure}

We can define the fractional difference between the first- and second-order Taylor expansions of the source position's time dependence as
\begin{equation}
    \frac{\frac{1}{2} (t' - t)^2\,{|\ddot{\skycoord}}_{0}(t)|}{(t' - t)\,{|\dot{\skycoord}}_{0}(t)|} = \frac{1}{2} (t' - t) \omega \frac{\sqrt{\cos^2 \delta \sin^2 [\alpha - \alpha_\text{zen}(t)] + \sin^2 \delta_\text{zen} \cos^2 \delta \cos^2[\alpha - \alpha_\text{zen}(t)]}}{\sqrt{\cos^2 \delta \cos^2[\alpha-\alpha_\text{zen}(t)] + \sin^2 \delta_\text{zen} \cos^2 \delta \sin^2[\alpha-\alpha_\text{zen}(t)]}}.
\end{equation}
Figure \ref{fig:source_loc_approx} plots this fractional difference for $t'-t = 1$ s. The maximum fractional difference across the visible hemisphere is less than a hundredth of a percent.

For short time integrations, this error is likely negligible. Instruments that employ long time integrations may benefit from evaluating time decorrelation with the second-order Taylor approximation. In that case, the visibility contribution (Equation \ref{eq:time_decorr_meas_eq_taylor_expanded}) becomes
\begin{equation}
    \Delta v_{jk}(\skycoord_0(t), t) = \frac{S_0}{\Delta t} B_{jk}(\skycoord_0(t)) e^{2\pi i \skycoord_0(t) \cdot \bm{u}_{jk}} \int_{t-\Delta t/2}^{t+\Delta t/2} dt' \, e^{2\pi i \left[(t'-t)\dot{\skycoord}_0(t) \cdot \bm{u}_{jk} + \frac{1}{2} (t'-t)^2\ddot{\skycoord}_0(t) \cdot \bm{u}_{jk} \right]}.
\end{equation}
The integral can be evaluated with Fresnel integrals.

\section{Converting Between Astronomical Coordinate Systems}
\label{app:coordinates}

Let $\theta$ be the zenith angle and $\phi$ be the azimuth. We can define a Cartesian coordinate system $(x, y, z)$ that relates these coordinates to points on a unit sphere, with a pole at zenith, such that
\begin{equation}
\begin{split}
    x &= \sin \theta \cos \phi \\
    y &= \sin \theta \sin \phi \\
    z &= \cos \theta.
\end{split}
\end{equation}
We define $\phi=0$, or $x$, to point to the east. $\phi$ increases to the north.

Zenith has a given right ascension $\alpha_\text{zen}$ and declination $\delta_\text{zen}$. We define a new spherical coordinate system $(\theta', \phi')$ with a pole at the North Pole, such that zenith lies at $\theta'_\text{zen} = \pi/2 - \delta_\text{zen}$, $\phi'_\text{zen}=0$. We can implement the coordinate transformation $(\theta, \phi) \rightarrow (\theta', \phi')$ with a rotation of $\pi/2 - \delta_\text{zen}$ about the $x$-axis.

In Cartesian coordinates, this rotation is represented as
\begin{equation}
    \begin{bmatrix}
    x' \\
    y' \\
    z'
    \end{bmatrix} = \begin{bmatrix}
    1 & 0 & 0 \\
    0 & \cos (\pi/2 - \delta_\text{zen}) & -\sin (\pi/2 - \delta_\text{zen}) \\
    0 & \sin (\pi/2 - \delta_\text{zen}) & \cos (\pi/2 - \delta_\text{zen})
    \end{bmatrix} \begin{bmatrix}
    x \\
    y \\
    z 
    \end{bmatrix}.
\end{equation}
Simplifying, this becomes
\begin{equation}
    \begin{bmatrix}
    x' \\
    y' \\
    z'
    \end{bmatrix} = \begin{bmatrix}
    1 & 0 & 0 \\
    0 & \sin \delta_\text{zen} & -\cos \delta_\text{zen} \\
    0 & \cos \delta_\text{zen} & \sin \delta_\text{zen}
    \end{bmatrix} \begin{bmatrix}
    x \\
    y \\
    z 
    \end{bmatrix}.
\end{equation}
Expanding, we get that
\begin{equation}
\begin{split}
    x' &= \sin \theta \cos \phi \\
    y' &= \sin \delta_\text{zen} \sin \theta \sin \phi - \cos \delta_\text{zen} \cos \theta \\
    z' &= \cos \delta_\text{zen} \sin \theta \sin \phi + \sin \delta_\text{zen} \cos \theta.
\end{split}
\end{equation}

Transforming back to spherical coordinates, we get that
\begin{equation}
\begin{split}
    \theta' &= \arccos z' = \arccos \left( \cos \delta_\text{zen} \sin \theta \sin \phi + \sin \delta_\text{zen} \cos \theta \right) \\
    \phi' &= \arctan2(y', x') = \arctan2(\sin \delta_\text{zen} \sin \theta \sin \phi - \cos \delta_\text{zen} \cos \theta, \, \sin \theta \cos \phi).
\end{split}
\end{equation}
The RA/Dec coordinates are given by
\begin{equation}
\begin{split}
    \alpha &= \alpha_\text{zen} - \phi' - \pi/2 \\
    \delta &= \pi/2 - \theta'
\end{split}
\end{equation}
Note that the Right Ascension, $\alpha$, increases to the East. At $\alpha = \alpha_\text{zen}$, $x'=0$. By contrast, at $\phi'=0$, $y'=0$. This motivates the factor of $\pi/2$ in the RA unit conversion.

We therefore get that
\begin{equation}
\begin{split}
    \alpha &= \alpha_\text{zen} - \arctan2(\sin \delta_\text{zen} \sin \theta \sin \phi - \cos \delta_\text{zen} \cos \theta, \, \sin \theta \cos \phi) - \pi/2 \\
    \delta &= \pi/2 - \arccos \left( \cos \delta_\text{zen} \sin \theta \sin \phi + \sin \delta_\text{zen} \cos \theta \right).
\end{split}
\end{equation}

We can also express this in terms of $l$ and $m$ (see Equations \ref{eq:l_def} and \ref{eq:m_def}). We then get that
\begin{equation}
\begin{split}
    \alpha &= \alpha_\text{zen} - \arctan2 \left(
    \sin \delta_\text{zen} \, m - \cos \delta_\text{zen} \sqrt{1 - l^2 -m^2}, \, l \right) - \pi/2 \\
    \delta &= \pi/2 - \arccos \left(\cos \delta_\text{zen} \, m + \sin \delta_\text{zen} \sqrt{1 - l^2 -m^2}  \right).
\end{split}
\end{equation}
From the first of these equations, we simplify to
\begin{equation}
    \tan\left[ \alpha_\text{zen} - \alpha - \pi/2 \right] = \frac{\sin \delta_\text{zen} m - \cos \delta_\text{zen} \sqrt{1 - l^2 -m^2}}{l}.
\end{equation}
$\tan\left[ \alpha_\text{zen} - \alpha - \pi/2 \right] = - \cot\left[ \alpha_\text{zen} - \alpha\right]$, so
\begin{equation}
    \tan\left[ \alpha_\text{zen} - \alpha \right] = \frac{-l}{\sin \delta_\text{zen} m - \cos \delta_\text{zen} \sqrt{1 - l^2 -m^2}}.
\end{equation}
Now from the second equation, we simplify to
\begin{equation}
    \sin \delta = \cos \delta_\text{zen} \, m + \sin \delta_\text{zen} \sqrt{1 - l^2 -m^2}.
\end{equation}
Solving for $l$ and $m$ gives
\begin{equation}
\begin{split}
    l &= \pm \cos \delta \, \sin[\alpha - \alpha_\text{zen}] \\
    m &= \cos \delta_\text{zen} \sin \delta \pm \sin \delta_\text{zen} \cos \delta \cos[\alpha - \alpha_\text{zen}]
\end{split}
\end{equation}
If we define $l$ as increasing to the East, then we use the lower signs:
\begin{equation}
\begin{split}
    l &= - \cos \delta \, \sin[\alpha - \alpha_\text{zen}] \\
    m &= \cos \delta_\text{zen} \sin \delta - \sin \delta_\text{zen} \cos \delta \cos[\alpha - \alpha_\text{zen}]
\end{split}
\end{equation}
This agrees with the expression given in Chapter 19 of \citealt{Taylor1999}.

\section{A More Exact Expression for Combined Bandpass Smearing and Time Decorrelation}
\label{app:joint_decorr_exact}

From Equation \ref{eq:joint_time_freq_vis_integral},
\begin{equation}
    \Delta v_{jk}(\skycoord_0(t), f, t) = \frac{1}{\Delta t} S_0(f) B_{jk}(\skycoord_0(t), f) \int_{t-\Delta t/2}^{t+\Delta t/2} dt' \, e^{2\pi i\skycoord_0(t') \cdot \bm{u}_{jk}(f)} \sinc \left[ \pi \frac{\Delta f}{f} \skycoord_0(t') \cdot \bm{u}_{jk}(f) \right].
\end{equation}
In \S\ref{s:time_and_freq_decorr} we make the assumption that the sinc function varies negligibly over $\Delta t$. If we relax that assumption, we can evaluate the integral with special functions.

Taylor expanding $\skycoord_0(t')$, as in Equation \ref{eq:taylor_exp} gives an integral of the form
\begin{equation}
    \int_{t-\Delta t/2}^{t+\Delta t/2} dt' \, e^{2\pi i (a+bt')} \sinc \left[ \pi \frac{\Delta f}{f} (a+bt') \right].
\end{equation}
If we impose a change of variables, such that $t'' = t'-t$, and adjust the limits of integration accordingly, we get \begin{equation}
    \int_{-\Delta t/2}^{\Delta t/2} dt'' \, e^{2\pi i (a+bt'')} \sinc \left[ \pi \frac{\Delta f}{f} (a+bt'') \right].
\end{equation}
where the constants
\begin{equation}
a = \skycoord_0(t) \cdot \bm{u}_{jk}(f)
\end{equation}
and
\begin{equation}
b = \dot{\skycoord}_0(t) \cdot \bm{u}_{jk}(f).
\end{equation}
From Euler's formula, the integral becomes
\begin{equation}
\int_{-\Delta t/2}^{\Delta t/2} dt'' \, \left( \cos \left[2\pi  (a+bt'') \right] + i\sin \left[2\pi  (a+bt'') \right] \right) \sinc \left[ \pi \frac{\Delta f}{f} (a+bt'') \right].
\end{equation}
Expanding the sinc function gives
\begin{equation}
\int_{-\Delta t/2}^{\Delta t/2} dt'' \, \frac{f}{\pi \Delta f (a+bt'')} \left( \cos \left[2\pi (a+bt'') \right]\sin \left[ \pi \frac{\Delta f}{f} (a+bt'') \right] + i\sin \left[2\pi (a+bt'') \right]\sin \left[ \pi \frac{\Delta f}{f} (a+bt'') \right] \right).
\end{equation}
Invoking trigonometric product identities, this becomes
\begin{equation}
\begin{split}
\int_{-\Delta t/2}^{\Delta t/2} dt'' \, \frac{f}{2 \pi \Delta f (a+bt'')} & \left( \sin \left[\pi (2 + \frac{\Delta f}{f})  (a+bt'') \right] \right. - \sin \left[\pi (2 - \frac{\Delta f}{f})  (a+bt'') \right] \\
&+ i\cos \left[\pi(2 - \frac{\Delta f}{f})  (a+bt'') \right]  \left. -i \sin \left[\pi(2 + \frac{\Delta f}{f})  (a+bt'') \right] \right).
\end{split}
\end{equation}
Evaluating gives
\begin{equation}
\begin{split}
    \frac{f}{2 \pi \Delta f b} &\left( - \operatorname{Si}\left[\pi (2 + \frac{\Delta f}{f}) (a- \frac{\Delta t}{2} b) \right] \right. + \operatorname{Si}\left[\pi (2 + \frac{\Delta f}{f}) (a+ \frac{\Delta t}{2} b) \right] \\
    & + \operatorname{Si}\left[\pi (2 - \frac{\Delta f}{f}) (a- \frac{\Delta t}{2} b) \right]  - \operatorname{Si}\left[\pi (2 - \frac{\Delta f}{f}) (a+ \frac{\Delta t}{2} b) \right] \\
    & - i \operatorname{Ci}\left[\pi (2 - \frac{\Delta f}{f}) (a- \frac{\Delta t}{2} b) \right] + i \operatorname{Ci}\left[\pi (2 - \frac{\Delta f}{f}) (a+ \frac{\Delta t}{2} b) \right] \\
    & + i \operatorname{Si}\left[\pi (2 + \frac{\Delta f}{f}) (a- \frac{\Delta t}{2} b) \right] \left. - i \operatorname{Si}\left[\pi (2 + \frac{\Delta f}{f}) (a+ \frac{\Delta t}{2} b) \right] \right), \\
\end{split}
\end{equation}
where $\operatorname{Si}$ and $\operatorname{Ci}$ are the sine integral and cosine integral special functions, respectively.

Plugging in the evaluated integral and substituting for $a$ and $b$, we get that the visibility component is
\begin{equation}
\begin{split}
    & \Delta v_{jk}(\skycoord_0(t), f, t) = \frac{f \, S_0(f) B_{jk}(\skycoord_0(t), f)}{2 \pi \Delta f \Delta t \, \dot{\skycoord}_0(t) \cdot \bm{u}_{jk}(f)} \\
    &\left( - \operatorname{Si}\left[\pi (2 + \frac{\Delta f}{f}) \left(\skycoord_0(t)- \frac{\Delta t}{2} \dot{\skycoord}_0(t) \right) \cdot \bm{u}_{jk}(f) \right] \right.  + \operatorname{Si}\left[\pi (2 + \frac{\Delta f}{f}) \left(\skycoord_0(t) + \frac{\Delta t}{2} \dot{\skycoord}_0(t) \right) \cdot \bm{u}_{jk}(f) \right] \\
    & + \operatorname{Si}\left[\pi (2 - \frac{\Delta f}{f}) \left(\skycoord_0(t)- \frac{\Delta t}{2} \dot{\skycoord}_0(t) \right) \cdot \bm{u}_{jk}(f) \right]  - \operatorname{Si}\left[\pi (2 - \frac{\Delta f}{f}) \left(\skycoord_0(t)+ \frac{\Delta t}{2} \dot{\skycoord}_0(t) \right) \cdot \bm{u}_{jk}(f) \right] \\
    & - i \operatorname{Ci}\left[\pi (2 - \frac{\Delta f}{f}) \left(\skycoord_0(t)- \frac{\Delta t}{2} \dot{\skycoord}_0(t) \right) \cdot \bm{u}_{jk}(f) \right]  + i \operatorname{Ci}\left[\pi (2 - \frac{\Delta f}{f}) \left(\skycoord_0(t)+ \frac{\Delta t}{2} \dot{\skycoord}_0(t) \right) \cdot \bm{u}_{jk}(f) \right] \\
    & + i \operatorname{Si}\left[\pi (2 + \frac{\Delta f}{f}) \left(\skycoord_0(t)- \frac{\Delta t}{2} \dot{\skycoord}_0(t) \right) \cdot \bm{u}_{jk}(f) \right]  \left. - i \operatorname{Si}\left[\pi (2 + \frac{\Delta f}{f}) \left(\skycoord_0(t)+ \frac{\Delta t}{2} \dot{\skycoord}_0(t) \right) \cdot \bm{u}_{jk}(f) \right] \right). \\
\end{split}
\label{eq:vis_component_combined_special_functions}
\end{equation}
This equation is a more accurate replacement for Equation \ref{eq:vis_component_combined} that does not require that $\Delta f \ll f$. While it is \textit{more} exact than Equation \ref{eq:vis_component_combined}, it nonetheless represents an approximation because the source motion is represented by its first-order Taylor expansion (see Appendix \ref{app:time_approx}).

\begin{figure}
    \centering
    \includegraphics[width=\linewidth]{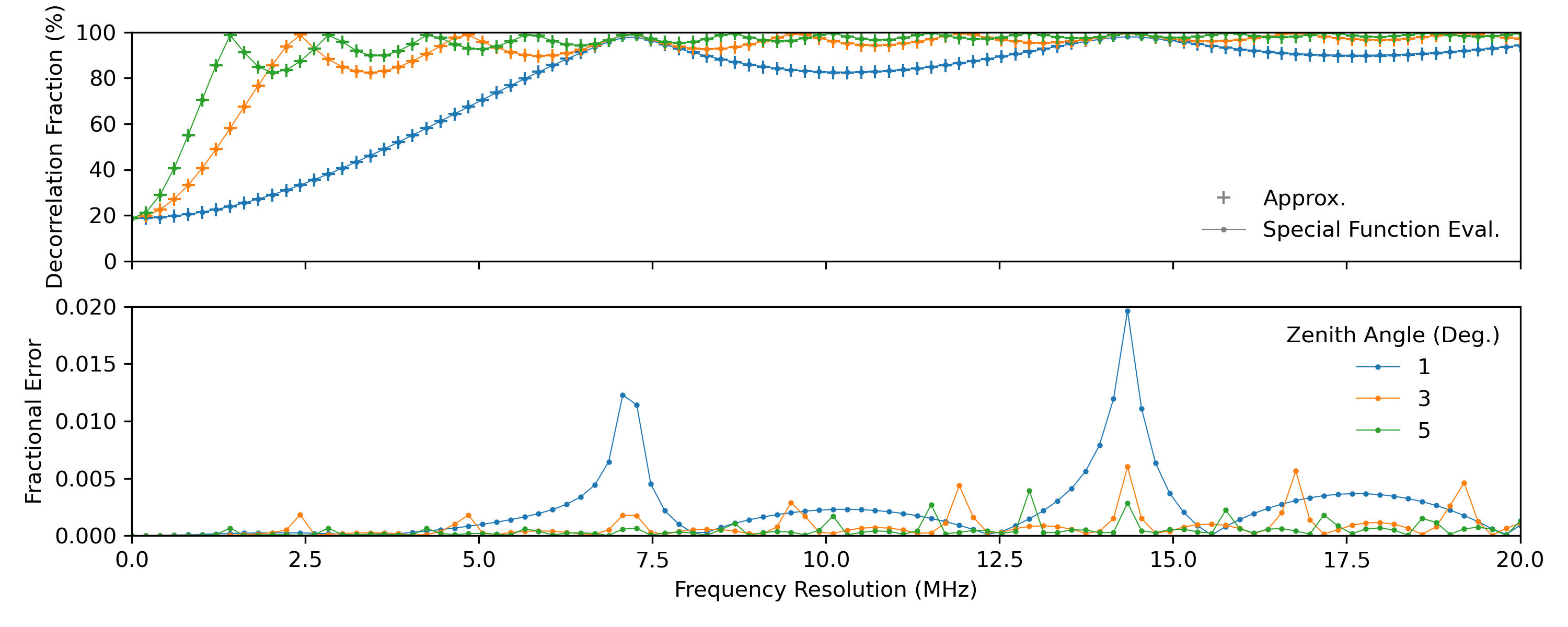}
    \caption{\textit{Top:} Plot of the decorrelation factor for combined bandwidth smearing and time decorrelation as a function of frequency resolution. Here we simulate a central frequency of 20 MHz, time resolution of 30 s, and telescope latitude of $37^\circ$, and we represent a 3 km east-west baseline. We calculate the decorrelation for sources due east of zenith at three zenith angles: $1^\circ$ (blue), $3^\circ$ (orange), and $5^\circ$ (green). We overplot the solutions calculated with the approximation presented in \S\ref{s:time_and_freq_decorr} and Equation \ref{eq:vis_component_combined} (plus symbols) and with the special function expression in Equation \ref{eq:vis_component_combined_special_functions} (dots and lines). The two solutions appear identical. \textit{Bottom:} Fractional deviation between the two solutions. This deviation captures approximation errors from the approximation made in \S\ref{s:time_and_freq_decorr} as well as potential numerical precision errors.}
\label{fig:decorr_approx}
\end{figure}

Figure \ref{fig:decorr_approx} compares decorrelation factors simulated from Equation \ref{eq:vis_component_combined_special_functions} and from the approximation in \S\ref{s:time_and_freq_decorr}.

\bibliography{sample701}{}
\bibliographystyle{aasjournalv7}



\end{document}